\documentclass[12pt]{article}

\usepackage{eurosym}
\usepackage{amsfonts}
\usepackage{amssymb}
\usepackage{graphicx}
\usepackage{amsmath}
\usepackage{amsthm}
\usepackage{enumerate}
\usepackage[title]{appendix}
\usepackage{natbib}
\usepackage{xcolor}
\usepackage{tikz}

\theoremstyle{plain}

\newtheorem{corollary}{Corollary}
\newtheorem{lemma}{Lemma}
\newtheorem{proposition}{Proposition}
\theoremstyle{definition}

\newtheorem{definition}{Definition}
\newtheorem{example}{Example}
\newtheorem{remark}{Remark}

\newcommand{\R}{\mathbb R}

\newcommand{\blank}{\mathrel{\;\cdot\;}}
\newcommand{\too}{\twoheadrightarrow}
\newcommand{\one}{\mathbf{1}}
\DeclareMathOperator{\Exp}{\mathbb{E}}
\DeclareMathOperator{\essinf}{ess\,inf}

\newcommand{\bars}{\overline s}
\newcommand{\rabs}{\underline s}

\newcommand{\rabb}{\underline b}
\newcommand{\barb}{\overline b}
\newcommand{\rabk}{\underline k}
\newcommand{\bark}{\overline k}

\newcommand{\rabrho}{\underline \rho}

\newcommand{\www}{\omega}
\newcommand{\bbb}{\beta}

\newcommand{\eee}{\varepsilon}

\begin{document}

\thispagestyle{empty}

\begin{center}

{\huge \textbf{Delegated Bidding$^*$}}

\bigskip
\bigskip
\bigskip

\begin{tabular}{ccc}
Idione Meneghel&&Larry Samuelson\\
Research School of Economics&&Departments of Economics\\
Australian National University&&Yale University\\
Canberra ACT 2600 Australia&&University of Wisconsin
\end{tabular}

\bigskip
\bigskip

December 10, 2026

\end{center}

\paragraph{Abstract}  
We study a situation in which principals hire agents to bid in an
auction.  The principals must induce their agents to (unobservably)
acquire costly information about the value of the object, and then
appropriately condition their bids on this information.  The
principals thus face a competing-mechanisms problem with
interdependent valuations among agents subject to moral hazard.  We
establish the existence of an equilibrium.  We characterize the
distortions induced in the agents' bids by the principals' efforts to
reduce the agents' rents, identifying circumstances under which these
distortions induce underbidding and overbidding.

\bigskip


\vfill

$^*$We thank George Mailath, Roger Myerson and Phil Reny for helpful comments and suggestions.  Larry Samuelson thanks the ANU for hospitality during a number of extended visits spent working on this project.

\clearpage


\setcounter{page}{1}

\begin{center}
{\huge \textbf{Delegated Bidding}}
\end{center}

\section{Introduction}

\subsection{Motivation}

We consider a collection of principals, each of whom must hire an agent to bid on her behalf in an auction.  Our interpretation is that constraints on time, attention and expertise force the principals to delegate bidding to their agents.  Charles Koch does not bid personally when Koch Industries'  Georgia-Pacific company bids in a timber auction, nor do the shareholders of Exxon Mobile convene to set bids in drilling-rights auctions.  

The principals engage in a game, where strategies consist of remuneration schemes offered to their agents.  A moral hazard problem arises within each principal-agent relationship---the principal must induce her agent to exert costly but unobservable effort in order to evaluate the object being sold, and then to bid appropriately given this information.     Each agent observes his own remuneration scheme,  forms a conjecture about the unobserved remuneration schemes of his fellow agents, and chooses a bid in the auction.  The agents' collective behavior induces payoff functions for the principals.  

We examine (pure) equilibria in which the agents' equilibrium conjectures are correct and the principals' remuneration schemes are mutual best responses, given the payoffs induced by the agents' behavior.   We characterize the distortions introduced into the agents' equilibrium bids by the principals' efforts to reduce the rents arising out of the agents' hidden actions.  Our basic result is that agents will underbid at low bids and overbid at high bids.  

\subsection{Preview}\label{see}

Section \ref{set} presents our model of delegated bidding.  In Sections \ref{pancake}--\ref{waffle}, we place assumptions directly on the {\em interim} and {\em ex post} payoff functions of the principal(s), with our analysis applying to any auction satisfying these assumptions.  We confirm that the framework encompasses a variety of commonly-studied and observed auction formats.  We do not attempt to identify an optimal auction---we are interested in how an agency relationship affects behavior in familiar auctions.

Sections \ref{bagel}--\ref{equus} present the agents' problem, the principals' problem, and the equilibrium concept.  We assume that each principal offers her agent a remuneration scheme consisting of a fixed fee and a payment for winning the auction, contingent on the bid with which the agent wins the auction.  We do not investigate remuneration schemes that condition on other information---we are interested in contracts that we view as reasonable approximations of existing agency relationships.   

Section \ref{eagle} characterizes the equilibrium.  Beginning with the agents, we show that for each profile of remuneration schemes offered by the principals, there exists a  profile of increasing bid functions that are mutual best responses for the agents.   Turning to the principals, we show that for any profile of increasing bid functions, there is a collection of remuneration schemes, each paying more to an agent for winning the auction with a lower rather than a higher bid, that induces the agents to implement these bid functions. 
	
Section \ref{blight} examines the equilibrium bidding distortions introduced by the agency relationship.  	 We compare the equilibrium bids with the bids that would be a best response for a principal bidding on her own behalf and hence facing no agency relationship.  We say that we have underbidding if the former are lower, and overbidding if the former are higher.   

Because the agents earn bonuses for winning the auction in our setting, one might suspect that overbidding is inevitable, reflecting the premium agents place on winning the auction.  This is not the case.  Principals pay their agents bonuses for winning the auction with {\em low} bids, and equilibrium may exhibit underbidding as well as overbidding.  Underbidding tends to occur at relatively low bids, while overbidding appears at higher bids.  This behavior is  consistent with the qualitative pattern established in  the empirical literature, discussed in Section \ref{bubble}.

The intuition  that the agency relationship pushes equilibrium bids away from those of a principal bidding on her own behalf is straightforward.  Marginal deviations from the latter bids have only a second-order effect on the principal's profits in the auction, but allow a first-order reduction in the hidden-action rent the principal must pay to the agent.  Section \ref{blight} makes this intuition precise.  

Section \ref{exist} confirms that an equilibrium exists.  Section \ref{pasta} places our work in the literature and Section \ref{out} concludes, including some remarks on the plausibility of principals distorting bids in response to agency considerations.

\section{The Delegated Bidding Problem}\label{set}

\subsection{The Auction}\label{pancake}
There is a single good to be sold via sealed-bid auction to one of a finite set $I$ of principals.  The principals cannot participate in the auction themselves.  Instead, each principal $i\in I$ has an associated agent, also denoted by $i$, who submits a bid on the principal's behalf.  We let $I$ denote the number of (as well as the set of) principals (and hence agents).  Each principal with her associated agent constitutes a {\em corporation} in the sense of Myerson \cite{Myerson1982}.

For every $i\in I$, we let $B_i=\{b_i^0,b_i^1,\ldots, b_i^{|B_i|-1}\}\subset \R$, with $b_i^0<b_i^1<\ldots< b_i^{|B_i|-1}$, denote the finite set of feasible bids for agent $i$.   
For each $i$, Nature draws a signal $s_i$ from the interval $[0,S]$ that is informative about the object's value.   Agent $i$ can observe the realization $s_i$, and can condition his bid on this realization,  if and only agent if $i$ pays an ``information cost'' $c_i> 0$.%
\footnote{We could allow some agents to have a zero cost of information acquisition.  A principal facing such an agent need provide no compensation to the agent, and there would be no distortions in the agent's bids.}
Otherwise, agent $i$ can forgo collecting the information and submit an uninformed bid.  We interpret the cost $c_i$ as the cost of research into the value of the object.  Agent $i$  cannot observe any other signals.   Principal $i$ cannot observe the signal $s_i$ (or any other signals), and cannot observe whether agent $i$ has collected information or submitted an uninformed bid.

We assume that principal $i$ can make payments to agent $i$ that include a fixed fee as well as, whenever the agent wins the auction, a bonus that depends on the winning bid.   In one interpretation, the bonuses represent literal financial payments.  Perhaps more relevantly, we think of the bonuses as reflecting career concerns, with agents valuing a record of winning auctions at favorable bids. 

A remuneration scheme for principal-agent pair $i$ thus specifies, for each bid $b_i$,  the (fixed plus bonus) payment $\www_i(b_i)$ made to the agent if the bid wins the auction.  The agent has limited liability---payments to the agent cannot dip below a lower bound, taken to be zero.  We view these remuneration schemes as capturing, at a reasonable level of abstraction, the remuneration schemes faced by bidding agents.%
\footnote{Allowing more flexible remuneration schemes would alter the analysis.  For example, it would be to a principal's advantage to also make bid-contingent payments that reward agents for losing auctions with high bids.  We are concerned that such payments would be counterproductive, on the grounds that agents can always find unobserved ways to seemingly bid in earnest while also ensuring that they lose the auction.  We know of no examples of principals paying bonuses for losing bids.}

We let $\mathcal{W}_i$ denote the set of functions from the set of feasible bids $B_i$ to positive real numbers, and hence the set of remuneration schemes for principal/agent pair $i$.  We endow each of the sets $\mathcal W_i$ with the Euclidean topology and endow the set $\mathcal{W}=\times_{i\in I} \mathcal W_i$ with the product topology.  

The agent has no intrinsic interest in the payoff of the auction, with the agent's payoff given by the payment received from the principal minus the agent's information-collection costs.   We follow the standard practice in models of limited liability of excluding additional complications by assuming the agent is risk neutral.

Each principal $i$ (simultaneously) chooses a remuneration scheme $\omega_i \in \mathcal{W}_i$.   Each agent $i$ observes $\omega_i$, but does not observe the remuneration schemes chosen by the other principals.  The agents then simultaneously collect information (or not) and submit bids in the auction, after which payments are made and payoffs are realized.   We assume that an agent breaks indifferences over multiple bids as directed by the principal.  In equilibrium, this will be the bid generating a higher payoff for the principal.%
\footnote{This assumption is innocuous, since otherwise an arbitrarily small adjustment in payments would make this bid a strict best response. } 

\begin{remark}
Allowing signals to be drawn from the continuum $[0,S]$ is important, as otherwise we cannot expect pure equilibria.   Assuming the bid sets $B_i$ are finite allows us to establish existence results analogous to the initial results of  Athey \cite{athey2001} and Reny and Zamir \cite{RandZ2004}, who first construct their arguments for models with finite sets of bids and then rely on relatively straightforward limiting arguments to cover infinite bid sets.    One might interpret finite bidding sets as representing multiples of a smallest bid increment.
\hfill\rule{.1in}{.1in}
\end{remark}

The joint signal $s$ is drawn from the density $f\colon [0,S]^{ I}\to \mathbb R$.  We assume that the density $f$ is atomless and strictly affiliated, with continuously differentiable marginal and conditional distributions, and with full support.%
\footnote{We assume $f$ is a Radon-Nykodym derivative with 	respect to the Lebesgue measure on  $[0,S]^{ I}$.  Appendix \ref{gumtree} defines strict affiliation.}
We let $s_{-i}\in [0,S]^{I-1}$ denote the vector of signals other than $s_i$.  We write $f(s_{-i}\mid s_i)$ for the probability density function of $s_{-i}$ conditional on $s_i$, and $f(s_i)$ for the marginal density function of $s_i$.  Let $\mu$ denote Lebesgue measure.

We assume that the (finite) bidding sets $B_i$ share a common minimum bid $b^0$.%
\footnote{We write the minimum bid as $b_i^0$ when emphasizing that it is placed by bidder $i$.}
We do not impose any additional restrictions on the sets $B_i$.  For example, we allow but do not require that $B_i\cap B_j = \{b^0\}$ (as do Reny and Zamir \cite{RandZ2004}, for example), which would rule out the possibility of ties in the auction.  At the other extreme, we allow $B_i = B_j$ for every pair of agents $i\neq j$, though again we do not require this.   	

We let $\mathcal{B}_i$ denote the set of measurable functions from
$[0,S]$ to $B_i$, with typical element $\bbb_i$.  Elements of this set will describe the bidding
behavior of an  agent.  We couple the set $[0,S]$ with the Borel $\sigma$-algebra and Lebesgue measure, and then work with the metric on the set $\mathcal B_i$ induced by the  $L_1$ norm. 

Let $\rho_i(b_i,b_{-i})$ be the probability that agent $i$ wins the auction with bid $b_i$ when the other agents' bids are given by $b_{-i}$.  We assume that a bidder with the highest bid wins the object. If there are multiple such bidders, we allow for any tie-breaking rule consistent with $\rho$ having the properties that (i)   the probability that bidder $i$ wins the auction does not increase if other bidders (whether participating in the tie or otherwise) increase their bids, and  (ii) there is a positive lower bound $\rabrho>0$ on the probability that each of the highest bidders wins the auction.  Hence, the tie-breaking rule can treat agents asymmetrically, but it cannot entirely exclude any of the high bidders.  

Let $u_i\colon \times_{j=1}^IB_j\times [0,S]^I\rightarrow \mathbb R$, written $u_i(b,s)$, denote principal $i$'s {\em ex post} expected payoff from, perhaps counterfactually,  being awarded the object given the profiles $b$ of bids and $s$ of signals.  Let $z_i\colon \times_{j=1}^IB_j\times [0,S]^I\rightarrow \mathbb R$ be principal $i$'s {\em ex post} expected payoff from losing the auction given the profiles $b$ of bids and $s$ of signals.  Notice that we allow the signals $s_{-i}$ as well as $s_i$ to be informative about the value of the object to principal $i$. We assume that $u_i$ is measurable and that, for every $b$, the function $u_i$ is nondecreasing in $s_{-i}$ and strictly increasing in $s_i$.    We assume that $z_i$ is measurable and nonincreasing in $b_i$.  We assume that $u_i$ and $z_i$ are bounded by $L_1$-integrable functions.

\begin{example}
Let  winning bidders pay their bid.  Let losing bidders make no payments and hence set $z_i(b,s)=0$.   Let $v_i$ be a function specifying principal~$i$'s valuation as a function of the profile of signals $s$ and the realization $\xi_i\in \Xi_i$ of a random variable distributed according to $G_i(\xi_i\mid s)$ conditional on $s$.  Let principal $i$'s monetary payoff upon winning be her valuation $v_i(s,\xi)$ minus her winning bid $b_i$.  Then we have 
\[
u_i(b,s) = \int_{\Xi_i} h_i(v_i(s,\xi_i)-b_i)dG_i(\xi_i\mid s),
\]		
where $h_i$ is a concave utility function capturing risk aversion on the part of principal~$i$.
\hfill\rule{.1in}{.1in}
\end{example} 

The {\em interim} expected payoff of the principal identifies her expected payoff upon her agent's having observed signal $s_i$ and submitted bid $b_i$, while the bidding strategies of the other agents are given by $\beta_{-i}$.  This {\em interim} payoff consists of the ``gross'' {\em interim} payoff $\pi_i(b_i,\beta_{-i}\mid s_i)$ minus any payments made to the agent.   The  gross {\em interim} payoff $\pi_i(b_i,\beta_{-i}\mid s_i)$ is given by
\begin{eqnarray*}
 \pi_i(b_i, \beta_{-i}\mid s_i)
 &=& \int_{[0,S]^{I-1}} \rho_i(b_i, \beta_{-i}(s_{-i})) u_i(b_i,\beta_{-i}(s_{-i}), s_{-i},s_i)
f(s_{-i}\mid s_i) \,d s_{-i}\\
&&~~+~
 \int_{[0,S]^{I-1}}(1- \rho_i(b_i, \beta_{-i}(s_{-i}))) z_i(b_i, \beta_{-i}(s_{-i}),s_{-i},s_i)
f(s_{-i}\mid s_i) \,d s_{-i}.
\end{eqnarray*}
We assume that the gross {\em interim} payoff  $\pi_i(b_i,\beta_{-i}\mid s_i)$ is continuously differentiable in $s_i$ and satisfies strict single crossing in $b_i$ and $s_i$ for individually rational bids.  That is, for values $\overline{b}_i > \underline{b}_i$ and $\overline{s}_i > \underline{s}_i$ for which each of the terms $\pi_i(b_i,\bbb_{-i}\mid s_i)$ in the following is nonnegative, we assume 
\begin{equation}\label{liszt}
\pi_i(\overline{b}_i, \beta_{-i} \mid \overline{s}_i) -
\pi_i(\underline{b}_i, \beta_{-i} \mid \overline{s}_i)
~>~
\pi_i(\overline{b}_i, \beta_{-i} \mid \underline{s}_i) -
\pi_i(\underline{b}_i, \beta_{-i} \mid \underline{s}_i).
\end{equation}
The strict inequality in  \eqref{liszt} ensures that our principals have unique best responses in the auction.  

Our final collection of assumptions is designed to exclude degenerate cases:

\begin{itemize}
	
\item[(A1)]  For each principal $i$ and every signal $s_i$, submitting bid $b_i^0$ ensures an {\em interim} payoff in the auction of at least zero.  In particular, we assume
\begin{eqnarray*}
	u_i(b_i^0,b_{-i},s_{-i},s_i)&\ge&0\\	
	z_i(b_i^0,b_{-i},s_{-i},s_i)&\ge&0
\end{eqnarray*}	
for all signals $s$ and bids $b_{-i}$.    In one common formulation, the bid $b_i^0$ implies exit from the auction, which ensures that the bidder does not win the object and makes no payment.   This assumption ensures that all of our principals are active participants in the auction.  
			
\item[(A2)]  For each principal $i$, there is a set of signals $[0,\tilde s_i]$ such that $f([0,\tilde s_i])\ge 2\eee>0$  and with the property that regardless of the other agents' signals and bids, a principal receiving such a signal would prefer the (at least zero) payoff of $b_i^0$ to winning at bid $b_i^1$ with positive probability.  In particular, we assume
\begin{eqnarray*}
	u_i(b_i^1,b_{-i},s_{-i},s_i)&<&0\\
	z_i(b_i^1,b_{-i},s_{-i},s_i)&\le&0,
\end{eqnarray*}	
for all $s_i\in[0,\tilde s_i]$, all $s_{-i}$, and all $b_{-i}$.  This will hold if the expected value of the object does not increase too rapidly in $s_i$ at $0$.  For example, it suffices that the expected value be Lipschitz or (more generally) absolutely continuous at $0$.   This assumption ensures that the object is sometimes of sufficiently little value that principal $i$ strictly prefers the lowest auction bid.
	
\item[(A3)]  For each principal $i$, there is a set of signals $[\tilde s_i,S]$  such that $f([\tilde s_i,S])\ge 2\eee>0$  and with the property that regardless of the other agents' signals, if bid $b_i^1$ wins the auction with positive probability, then principal $i$  would prefer bid $b_i^1$ to $b_i^0$.  In particular,  we require
\begin{align*}
&\min\{\underline \rho u_i(b_i^1,b_{-i},s_{-i},s_i)+(1-\underline \rho)z_i(b_i^1,b_{-i},s_i,s_{-i}), u_i(b_i^1,b_{-i},s_{-i},s_i)\}~>~z_i(b_i^0,b_{-i},s_i,s_{-i})\\
&u_i(b_i^1,b_{-i},s_{-i},s_i)~>~\max\{(1-\underline \rho)u_i(b_i^0,b_{-i},s_{-i},s_i)+\underline \rho z_i(b_i^0,b_{-i},s_i,s_{-i}),z_i(b_i^0,b_{-i},s_i,s_{-i})\},
\end{align*}
for all $s_i\in [\tilde s_i,S]$  and all $s_{-i}$ and all $b_{-i}$.   To build intuition, consider the case in which losers make no payments and ties are broken equiprobably, so that these conditions become
\begin{eqnarray*}
\frac1I u_i(b_i^1,b_{-i},s_{-i},s_i)&>&0\\
u_i(b_i^1,b_{-i},s_{-i},s_i)&>&\left(1-\frac{1}{I}\right)u_i(b_i^0,b_{-i},s_{-i},s_i)
\end{eqnarray*}
for all $s_i\in [\tilde s_i,S]$.  The first condition then indicates that there exists sufficiently favorable news that principal $i$ would rather tie with a bid $b_i^1$ than bid $b_i^0$ and lose the object.  The second condition indicates that principal $i$ would rather win the object outright at bid $b_i^1$ than tie to win the object at bid $b_i^0$.  This assumption ensures that there is no principal for whom the object is so worthless and signal so uninformative that the best the principal can do is submit a (low) constant bid that ensures either losing the auction or tying at bid $b_i^0$.
	
\end{itemize}

One can view these assumptions as requiring that information is valuable and the bidders in the auction are not too asymmetric.  An implication is that if there were no agents and principals could costlessly observe signals and bid on their own behalf, then there exists an equilibrium in which no bidder has a constant best response. 

\subsection{Examples}\label{waffle}

We present several examples of common auctions, representing various formats, that satisfy these assumptions. The assumptions on the sets $B_i$ and the functions $\rho_i$ and $u_i$ are immediate in each case, and we focus on confirming the single crossing condition \eqref{liszt}.

\begin{example}[First-price auction with affiliated signals and private values]
 
In the case of a first-price auction with private values, we have $u_i(b, s) = u_i(b_i, s_i)$.%
\footnote{Studies of private-value first-price auctions illustrating various of the features we accommodate, such as asymmetry, affiliation and risk aversion, include Maskin and Riley \cite{MandR1984}, Matthews \cite{Matthews1987,Matthews1983}, Milgrom and Weber \cite{MandW1982}, Myerson \cite{Myerson1981}, Prokopovych and Yannelis \cite{PandY2019} and Reny and Zamir \cite{RandZ2004}.}
The principal's gross {\em interim} payoff is given by
\begin{align*}
\pi_i(b_i, \beta_{-i}\mid s_i)
& = \int_{[0,S]^{I-1}} \rho_i(b_i, \beta_{-i}(s_{-i})) u_i(b_i, s_i)
f(s_{-i}\mid s_i) \,d s_{-i}\nonumber \\
& = u_i(b_i, s_i)\int_{[0,S]^{I-1}} \rho_i(b_i, \beta_{-i}(s_{-i}) )
f(s_{-i}\mid 		s_i) \,d s_{-i} \nonumber\\
& = u_i(b_i, s_i) p(b_i, \beta_{-i}\mid s_i),
\end{align*}
where $p(b_i, \beta_{-i}\mid s_i)$ 
is the probability   that bid $b_i$ wins the auction, given signal $s_i$ and given the bid functions $\beta_{-i}$ of the other agents.
  
 We assume that the difference   $u_i(\overline{b}_i, s_i) - u_i(\underline{b}_i, s_i)$ is   nondecreasing in $s_i$ for every $\overline{b}_i$ and   $\underline{b}_i$ such that $\overline{b}_i > \underline{b}_i$. We  let $b^0_i=0$ and $u_i(0, s_i)\geq 0$ for every $s_i$.%
 \footnote{One case satisfying these assumptions and allowing for risk-averse principals, is that in which $u_i(b_i, s_i) = h_i(s_i - b_i)$
  for some strictly increasing and concave utility function $h_i\colon \R\to \R$.   The concavity of $h_i$ ensures that  $u_i(\overline{b}_i, s_i) - u_i(\underline{b}_i, s_i)$ is  nondecreasing.  In particular, let 
  $\overline{b}_i > \underline{b}_i$,  $\overline{s}_i > \underline{s}_i$, and
  $\alpha = \frac{\overline{s}_i - \underline{s}_i}{\overline{s}_i -
    \underline{s}_i + \overline{b}_i - \underline{b}_i}$.  Then we have 
 \begin{align*}
\overline{s}_i - \overline{b}_i
& = \alpha (\overline{s}_i - \underline{b}_i) + (1-\alpha)
(\underline{s}_i - \overline{b}_i) \qquad \text{and} \\
\underline{s}_i - \underline{b}_i
& = (1-\alpha) (\overline{s}_i - \underline{b}_i) + \alpha
 (\underline{s}_i - \overline{b}_i) ,
  \end{align*}
 and hence the concavity of $h_i$ implies the required property that
 \[
 h_i(\overline{s}_i - \overline{b}_i) + h_i(\underline{s}_i -
 \underline{b}_i) \geq h_i(\overline{s}_i - \underline{b}_i) +
 h_i(\underline{s}_i - \overline{b}_i).
 \]
}
Finally, we assume that  the ``fictitious valuation'' $u_i(b_i,s_i)f(s_{-i}\mid s_i)$ is increasing in $s_i$ (as do Lizzeri and Persico \cite{LandP2000}).  This in turn ensures that for any bid $b_i$ and profile of increasing bid functions $\beta_{-i}$, the gross {\em interim} payoff $\pi_i(b_i,\beta_{-i}\mid s_i)$ is increasing in $s_i$.

 To verify the strict single crossing captured by \eqref{liszt}, let 
  $\overline{b}_i > \underline{b}_i$ and
  $\overline{s}_i > \underline{s}_i$ such that
  $u_i(\overline{b}_i, \underline{s}_i) > 0$. From
  Lemma~\ref{lem:p_logsup}, it follows that
\[
  \frac{p(\overline{b}_i, \beta_{-i} \mid \overline{s}_i)
	}{p(\underline{b}_i,
	\beta_{-i} \mid \overline{s}_i)} > \frac{p(\overline{b}_i, \beta_{-i} \mid
	\underline{s}_i)}{p(\underline{b}_i, \beta_{-i} \mid
	\underline{s}_i) }.
\]
Using $u_i(\overline{b}_i, \bars_i) - u_i(\underline{b}_i, \bars_i)\ge u_i(\overline{b}_i, \rabs_i) - u_i(\underline{b}_i, \rabs_i)$, we obtain
  \[
    \frac{p(\overline{b}_i, \beta_{-i} \mid \overline{s}_i)
      u_i(\overline{b}_i, \overline{s}_i)}{p(\underline{b}_i,
      \beta_{-i} \mid \overline{s}_i) u_i(\underline{b}_i,
      \overline{s}_i)} > \frac{p(\overline{b}_i, \beta_{-i} \mid
      \underline{s}_i) u_i(\overline{b}_i,
      \underline{s}_i)}{p(\underline{b}_i, \beta_{-i} \mid
      \underline{s}_i) u_i(\underline{b}_i, \underline{s}_i)}
  \]
or equivalently 
\[
\frac{\pi_i(\overline{b}_i, \beta_{-i} \mid \overline{s}_i)
}{\pi_i(\underline{b}_i,
	\beta_{-i} \mid \overline{s}_i)} > \frac{\pi_i(\overline{b}_i, \beta_{-i} \mid
	\underline{s}_i)}{\pi_i(\underline{b}_i, \beta_{-i} \mid
	\underline{s}_i) }.
\]
Using the fact that the gross {\em interim} payoff $\pi_i(b_i,\beta_{-i}\mid s_i)$ is increasing in $s_i$, this 
implies the strict single crossing condition \eqref{liszt}.
  \hfill\rule{.1in}{.1in}
\end{example}

\begin{example}[First-price, common value auction]
  Consider a first-price auction for a single object with a common value.%
  \footnote{Wilson \cite{Wilson1977} and Milgrom and Weber \cite{MandW1982} examine first-price common value auctions.} 
  
  The value $v$ of the object being auctioned is an
  unknown random variable. Each bidder $i$ observes a private
  signal $s_i$ informative of the value. Let $g(v,s)$ denote the
  joint density distribution of the value $v$ and the vector of signals $s$. We assume that $g$ is strictly affiliated and that signals are
  identically and conditionally (given the value $v$) independently distributed.  The marginal distribution $f(s)$ is thus strictly affiliated.  Under these assumptions $\Exp [v\mid s_i]$ is
  strictly increasing in $s_i$.  We again assume that the fictitious valuation $\mathbb E[v\mid s_i]f(s_{-i}\mid s_i)$ is increasing in $s_i$.  We also assume that $b_i^0=0$ and $\Exp[v\mid s_i]\geq 0$ for every
  $s_i$.

The gross {\em interim}  expected payoff for principal $i$ is given by
  \[
    \pi(b_i, \beta_{-i}\mid s_i) = (\Exp [v\mid s_i] - b_i) p(b_i,
    \beta_{-i}\mid s_i)\,.
  \]
  To verify the strict single crossing condition \eqref{liszt}, we note that if $\overline{b}_i > \underline{b}_i$ and
  $\overline{s}_i > \underline{s}_i$ are such that
  $\Exp [v\mid \underline{s}_i] - \overline{b}_i \geq 0$, then

  \[
    (\Exp [v\mid \overline{s}_i] - \overline{b}_i ) (\Exp [v\mid
    \underline{s}_i] - \underline{b}_i) > (\Exp [v\mid \overline{s}_i]
      - \underline{b}_i) (\Exp [v\mid \underline{s}_i] -
      \overline{b}_i)\,.
  \]
  From Lemma~\ref{lem:p_logsup}, it follows that
  \[
    \frac{p(\overline{b}_i, \beta_{-i} \mid \overline{s}_i) (\Exp
      [v\mid \overline{s}_i] - \overline{b}_i )}{p(\underline{b}_i,
      \beta_{-i} \mid \overline{s}_i) (\Exp [v\mid \overline{s}_i] -
      \underline{b}_i )} > \frac{p(\overline{b}_i, \beta_{-i} \mid
      \underline{s}_i) (\Exp [v\mid \underline{s}_i] - \overline{b}_i
      )}{p(\underline{b}_i, \beta_{-i} \mid \underline{s}_i) (\Exp
      [v\mid \underline{s}_i] - \underline{b}_i )}\,.
  \]
This implies the strict single crossing condition \eqref{liszt}.
 \hfill\rule{.1in}{.1in}
\end{example}

\begin{example}[Contest]
  Consider a contest where principal $i$'s gross {\em interim} expected payoff is given by%
  \footnote{See Corch{\'o}n and Marini \cite{CandS2018}, Krishna and Morgan \cite{KandM1997}, Prokopovych and Yannelis \cite{PandY2023}, Siegel \cite{Siegel2014}, and  Vojnovi{\'c} \cite{vojnovic2016} for points of entry into the large literature on contests.}
  \begin{align*}
    \pi_i(b_i, \beta_{-i}\mid s_i) = 
    & \int_{[0,S]^{I-1}} \rho_i(b_i, \beta_{-i}(s_{-i})) v_i(s)
      f(s_{-i}\mid s_i) \,d s_{-i} \\
    & \qquad - \int_{[0,S]^{I-1}}
      z_i(b_i, s) f(s_{-i}\mid s_i) \,d s_{-i}\,.
  \end{align*}
We interpret this expression as follows. Given the profile of signals $s$, winning the contest gives principal $i$ a benefit equal to $v_i(s)$.  Regardless of winning or losing the contest, every principal $i$ must incur a cost equal to $z_i(b_i, s)$, which depends on principal $i$'s level of effort $b_i$ and the profile of signals $s$.

We assume that $v_i(s)\geq 0$ for  every $s$, and that the fictitious valuation $v_i(s) f(s_{-i}\mid s_i)$
  is strictly increasing in $s_i$ for every $s_{-i}$ (as do Krishna and Morgan  \cite{KandM1997} and Siegel \cite{Siegel2014}). Furthermore, we
  assume that $z_i(b_i, s)$ is strictly increasing in the effort $b_i$
  for every $s$, $z_i(b_i, s)\geq 0$, and the bid
  $b^0_i\in B_i$ satisfies $z_i(b^0_i, s) = 0$ for every
  $s$. Finally, we assume that the function
  $z_i(b_i, s) f(s_{-i}\mid s_i)$ has
  decreasing differences in $(b_i, s_i)$ for every $s_{-i}$.

To verify single crossing, we show that, if $\overline{b}_i$ and $\underline{b}_i$ are
  effort levels such that $\overline{b}_i > \underline{b}_i$ and
  $\pi(\overline{b}_i, \beta_{-i}\mid \tilde{s}_i) - \pi(\underline{b}_i,
  \beta_{-i}\mid \tilde{s}_i)\geq 0$ for some $\tilde{s}_i$, then
  $\pi(\overline{b}_i, \beta_{-i}\mid s_i) -
  \pi(\underline{b}_i, \beta_{-i}\mid s_i)$ is strictly increasing in
  $s_i$.  In particular, for every $s_i$, we have that
  \begin{align*}
    \pi_i(\overline{b}_i, \beta_{-i}\mid s_i) - \pi_i(\underline{b}_i,
    \beta_{-i}\mid s_i)
    & = \int_{[0,S]^{I-1}} [\rho_i(\overline{b}_i, \beta_{-i}(s_{-i}))
      - \rho_i(\underline{b}_i, \beta_{-i}(s_{-i})) ] v_i(s)
      f(s_{-i}\mid s_i) \,d s_{-i} \\
    & \qquad - \int_{[0,S]^{I-1}}
      [z_i(\overline{b}_i, s) - z_i(\underline{b}_i, s)] f(s_{-i}\mid
      s_i) \,d s_{-i}\,.
  \end{align*}
  If $\pi(\overline{b}_i, \beta_{-i}\mid \tilde{s}_i) -
  \pi(\underline{b}_i, \beta_{-i}\mid \tilde{s}_i)\geq 0$, then, given
  that $z_i(\overline{b}_i, s) > z_i(\underline{b}_i, s)$ for every
  $s$, it must be that
  $\rho_i(\overline{b}_i, \beta_{-i}(s_{-i})) - \rho_i(\underline{b}_i,
  \beta_{-i}(s_{-i})) > 0$ for every $s_{-i}$ in some set with positive
  Lebesgue measure. Therefore, the first term is strictly increasing
  in $s_i$. Moreover, because
  $z_i(b_i, s) f(s_{-i}\mid s_i)$ has
  decreasing differences in $(b_i, s_i)$ for every $s_{-i}$, the
  second term (including the negative sign) is increasing in $s_i$. Therefore, $\pi(\overline{b}_i,
  \beta_{-i}\mid s_i) - \pi(\underline{b}_i, \beta_{-i}\mid s_i)$
  is strictly increasing in $s_i$, giving \eqref{liszt}.\hfill\rule{.1in}{.1in}
\end{example}

\begin{example}[Second-price auction]
	Consider a second-price auction in which each bidder~$i$ submits a
	sealed bid $b_i\in B_i$, and 
	bidder~$i$'s payoff, given the profile of bids $b$, is given by%
	\footnote{Krishna and Rosenthal \cite{KandR1996}, Milgrom \cite{Milgrom1981}, and Milgrom and Weber \cite{MandW1982} examine second price auctions.}
	\[
	u_i(b,s) = \rho_i(b) \left[s_i - \max_{j\neq i} b_j\right]\,.
	\]
	In this case, principal $i$'s gross {\em interim} payoff is given
	by
	\begin{align*}
		\pi_i(b_i, \beta_{-i}\mid s_i)
		& = \int_{[0,S]^{I-1}} u_i(b,s) f(s_{-i}\mid s_i) \,d
		s_{-i} \\
		& = \int_{[0,S]^{I-1}} \rho_i(b_i, \beta_{-i}(s_{-i})) \left[s_i -
		\max_{j\neq i} \beta_j(s_j)\right] f(s_{-i}\mid s_i) \,d s_{-i}\,.
	\end{align*}
	
	For every $s_i$, we have that
	\begin{align*}
		& \pi_i(\overline{b}_i, \beta_{-i}\mid s_i) - \pi_i(\underline{b}_i,
		\beta_{-i}\mid s_i) \\
		& \qquad = \int_{[0,S]^{I-1}} [\rho_i(\overline{b}_i,
		\beta_{-i}(s_{-i})) - \rho_i(\underline{b}_i, \beta_{-i}(s_{-i}))] \left[s_i -
		\max_{j\neq i} \beta_j(s_j)\right] f(s_{-i}\mid s_i) \,d s_{-i}\,.
	\end{align*}
	Notice that $\pi_i(\overline{b}_i, \beta_{-i}\mid s_i) -
	\pi_i(\underline{b}_i, \beta_{-i}\mid s_i)\geq 0$ for any $s_i$ satisfying
	$s_i\geq \overline{b}_i$.

Turning to single crossing, we note that the difference $\pi_i(\overline{b}_i, \beta_{-i}\mid s_i) - \pi_i(\underline{b}_i,
\beta_{-i}\mid s_i)$ will be strictly increasing in $s_i$, giving the strict single crossing condition \eqref{liszt}, as long as $[\rho_i(\overline{b}_i,
\beta_{-i}(s_{-i})) - \rho_i(\underline{b}_i, \beta_{-i}(s_{-i}))]$ is strictly positive on a set of positive measure.    This must be the case in a first-price or all-pay auction---a higher bid can give a higher gross {\em interim} payoff than a lower bid only if the former entails a higher probability of winning the auction (because the former incurs a higher payment conditional on winning).  In a second-price auction, this need not be the case, and hence we can be sure only that \eqref{liszt} is satisfied with a weak inequality in the consequent.  However, this weak inequality will suffice for all of our subsequent results if we make the following two assumptions.  First, in the corresponding second-price auction in which principals have costless access to information and bid on their own behalf, we restrict attention to the dominant strategy equilibrium (delivering a counterpart of Lemma \ref{dead}).  Second, in the auction with agency, if principal $i$ is indifferent over multiple bids that the principal might induce the agent to place, the principal induces the highest bid that does not exceed the agent's signal, and hence does not exceed the principal's {\em ex post} gross expected payoff from being awarded the object (delivering a counterpart of Lemma \ref{singleton}).  
\hfill\rule{.1in}{.1in}
\end{example}

\begin{example}[First-price auction with affiliated signals,
	interdependent values, and no ties]
	We next consider the case in which values are interdependent and
	ties are not possible.%
	\footnote{Reny and Zamir \cite[Section 3.2]{RandZ2004} present an example showing that if ties in bidding
		are allowed, then the single crossing condition \eqref{liszt} may
		fail, disrupting our subsequent argument that best responses are
		monotonic.  Their $\theta$ plays the role of our $b^0$.}
	
	We assume that $u_i(b_i, s) = v_i(s) - b_i$, where $v_i(s)$ is an
	increasing function in $s$. We also assume that there exists a bid
	$b^0_i\in B_i$ for every $i$ such that $u_i(b^0_i, s) = 0$ for
	every $s$, and that $B_i\cap B_j = \{b^0\}$ for every $i\neq
	j$. We do not require that $0\in B_i$.  In particular, a (possibly personal) reserve
	price can be accommodated by letting $\min B_i\setminus\{b^0_i\} = r_i$ for some
	$r_i > 0$.
	For a special case satisfying these assumptions, let (for each
	$i\in I$)
	\[
	v_i(s) = \sum_{j\in I}\alpha_{ij}s_j,
	\]
	for some $\alpha_{ij}\geq 0$.
	
	We can write the gross {\em interim} payoff of principal $i$ as
	\[
	\pi_i(b_i, \beta_{-i}\mid s_i) = \int_{[0,S]^{I-1}} \chi(b_i,
	\beta_{-i}(s_{-i})) [v_i(s_i, s_{-i}) - b_i] f(s_{-i}\mid s_i) \,d
	s_{-i}\,,
	\]
	where $$\chi(b_i, \beta_{-i}(s_{-i})) =
	\begin{cases}
		1 & \text{if } b_i > \max_{j\neq i} \beta_j(s_j) \\
		0 & \text{if } b_i < \max_{j\neq i} \beta_j(s_j)
	\end{cases}.$$
To check that $\pi_i$ satisfies
	\eqref{liszt}, take $s_i$ and
	$\overline{b}_i > \underline{b}_i$ such that
	$\pi_i(\overline{b}_i, \beta_{-i}\mid s_i) -
	\pi_i(\underline{b}_i, \beta_{-i}\mid s_i) \geq
	0$. Then
	\begin{align*}
		& \pi_i(\overline{b}_i, \beta_{-i}\mid s_i) -
		\pi_i(\underline{b}_i, \beta_{-i}\mid s_i) \\
		& \qquad = \int_{[0,S]^{I-1}} [\chi(\overline{b}_i,
		\beta_{-i}(s_{-i})) - \chi(\underline{b}_i, \beta_{-i}(s_{-i}))]
		[v_i(s_i, s_{-i})-\overline{b}_i] f(s_{-i}\mid s_i) \,d s_{-i} \\
		& \qquad - [\overline{b}_i-\underline{b}_i] \int_{[0,S]^{I-1}}
		\chi(\underline{b}_i, \beta_{-i}(s_{-i})) f(s_{-i}\mid s_i) \,d
		s_{-i}.
	\end{align*}
	From Milgrom and Weber (\cite{MandW1982}, Theorem 5), the first term
	is nondecreasing. The second term is strictly decreasing in $s_i$ as
	long as $\underline{b}_i$ wins with positive probability.
	\hfill\rule{.1in}{.1in}
\end{example}

\subsection{The Agents' Problem}\label{bagel}

Suppose that each principal has selected a remuneration scheme  $\omega_i \in
\mathcal{W}_i$ and that each agent $i$ has observed (only) $\omega_i$.   

Fix a profile of bid functions $\beta_{-i}\in \times_{j\neq i} \mathcal{B}_j$ of 
agents other than agent~$i$.  The probability $p(b_i, \beta_{-i}\mid s_i)$ that agent $i$ wins the
object at bid $b_i$ after observing $s_i$ is given by 
\begin{equation}\label{sonata}
p(b_i, \beta_{-i}\mid s_i) = \int_{E(b_i)}
\rho_i(b_i,\beta_{-i}(s_{-i})) f(s_{-i}\mid s_i)d s_{-i}\,,
\end{equation}
where $E(b_i) = \{s_{-i}\colon \max_{j\neq i} \beta_j(s_j)\leq b_i\}$.

If agent $i$ collects information, then agent~$i$ will choose a bid function $\beta_i\in
\mathcal{B}_i$ to maximize the payoff
\begin{equation}\label{noodle}
\Pi_i^A(\omega_i,  \beta_i, \beta_{-i})   = \int_0^S
  p(\beta_i(s_i), \beta_{-i}\mid s_i) \omega_i(\beta_i(s_i)) 
  f(s_i)d s_i.
\end{equation}
We refer to such a bid function as an {\em informed} bid function.
If agent $i$ does not collect information, then $i$ will choose an {\em  uniformed} bid $b_i$ to maximize the payoff
\begin{equation*}
 \int_0^S p(b_i, \beta_{-i}\mid
s_i) \omega_i(b_i) f(s_i)
d s_i  ~=~ \omega_i(b_i)q(b_i,\beta_{-i}),
\end{equation*}
where
\[ 
q(b_i,\beta_{-i})=  \int_0^S p(b_i, \beta_{-i}\mid
s_i) \omega_i(b_i) f(s_i)
d s_i
\]
is the probability that the bid $b_i$, offered by an uninformed agent, wins the auction.%
\footnote{We have written the agent's problem in \emph{ex ante} terms.  Given a solution to this problem, we can find a corresponding solution for the agent's \emph{interim} problem, possibly modifying  the strategies of the players on a set of signals with zero measure in the process.}

We will focus on equilibria in which all agents are induced to collect information.  The correspondence describing the behavior of agent~$i$, given that $i$ collects information, is given by
\[
  \Phi^A_i(\beta_{-i}\mid \omega_i) = \arg\max_{\beta_i\in
    \mathcal{B}_i} \Pi^A_i(\omega_i,  \beta_i, \beta_{-i}).
\]
In an equilibrium in which the agents collect information, the agents' bid functions must constitute  a fixed point of the product
correspondence
\[
  \Phi^A(\beta\mid \omega) = \times_{i\in I}
  \Phi^A_i(\beta_{-i}\mid \omega_i)\,.
\]
The equilibrium conditions will also include a provision ensuring that no agent finds eschewing information collection a profitable deviation.

\subsection{The Principals' Problem}\label{prime}

If principal $i$ induces her agent to forbear information and submit an uninformed bid, while the other agents choose bid functions $\beta_{-i}$, then principal $i$'s payoff is given by
\[
\max_{b_i\in B_i}\int_0^S\pi_i(b_i,\beta_{-i}\mid s_i)f(s_i)ds_i.
\]
In this case, the principal need provide the agent with no compensation, making the agent indifferent over all bids in $B_i$ while directing the agent to choose the principal's preferred bid.

If principal $i$ chooses a remuneration scheme $\omega_i\in \mathcal{W}_i$ that induces the agent to choose bid function $\beta_i\in \mathcal B_i$, while  the other agents choose bid functions $\beta_{-i}$, then principal $i$'s payoff is given by%
\begin{eqnarray}
\Pi^P_i(\omega_i,  \beta_i, \beta_{-i})& =&
	 \int_0^S [\pi_i(\beta_i(s_i),\beta_{-i}\mid s_i) 	- p(\beta_i(s_i),
	\beta_{-i}\mid s_i) \omega_i(\beta_i(s_i)) 
	] f(s_i) d s_i~~~~~~\label{alphonse}\\
	&=& \Pi^{auc}_i( \beta_i, \beta_{-i})
	-\Pi_i^A(\omega_i,  \beta_i, \beta_{-i}) .\label{gaston}
	\end{eqnarray}

Conditions \eqref{alphonse} and \eqref{gaston} define the payoff $\Pi^P_i(\omega_i,  \beta_i, \beta_{-i})$  for all triples $(\www_i,\bbb_i,\bbb_{-i})$.    However, the agency relationship imposes constraints that will preclude some such triples.  Given a collection of bids $\beta_{-i}$ for the other agents, principal $i$ is restricted to remuneration schemes $\www_i$ and bid functions  $\beta_i$ that are incentive compatible for agent $i$,  that is, 
\begin{equation}\label{beach}
	\beta_i\in   \Phi^A_i(\beta_{-i}\mid \omega_i).
\end{equation}
If $\beta_i$ is not a constant function, principal $i$ must also ensure that agent $i$ finds it optimal to collect information, or
\begin{eqnarray}\label{boys}
\hspace{-.5in}	\int_0^S p(\beta_i(s_i), \beta_{-i}\mid s_i) \omega_i(\beta_i(s_i))
	f(s_i) \,d s_i&\geq&
	\max_{b_i\in B_i} \int_0^S p(b_i, \beta_{-i}\mid
	s_i) \omega_i(b) f(s_i)
	d s_i + c_i,~~~~~\\
	&=& \max_{b_i\in B_i} \omega_i(b_i)q(b_i,\beta_{-i})+c_i.\nonumber
\end{eqnarray}
For some specifications of $\beta_{-i}$, this information-gathering constraint will be impossible to satisfy.  For example, if the bid functions of all other agents are constant, the probability of winning the auction with a given bid does not vary with the agent's signal.  There is then no remuneration scheme that will prompt agent $i$ to collect information.  Lemma \ref{muffin} shows that there exist equilibria in which bid functions are not constant and agents are induced to collect information.  Given a bid function $\beta_i$ for principal $i$ and a profile $\beta_{-i}$ of bid functions for the other principals, let $\mathcal W_i(\beta_i,\beta_{-i})$ denote the (possibly empty) set of remuneration schemes that induce the agent to collect information and bid according to $\beta_i$, i.e., the set of remunerations schemes satisfying \eqref{beach}--\eqref{boys}.

Incorporating these constraints, we define a joint best-response correspondence for principals who induce their agents to collect information.  We view each principal $i$ as taking as given the bid functions of the other agents, and then choosing a remuneration scheme $\www_i$ that makes it a best response for agent $i$ to collect information and choose the bid function $\bbb_i$.   This gives the correspondence:%
\footnote{The set of remuneration schemes $\www_i$ is not compact, being unbounded above, and we have not established that $\mathcal B_i$ is compact.  Hence, we should in principle replace each maximum by a supremum.  We will show that all  maxima are attained. }
\begin{eqnarray}
\Phi^P_i(\bbb_{-i}) &=& \arg\max_{\bbb_i\in \mathcal B_i}\max_{\www_i\in\mathcal W_i}\Pi^P_i(\omega_i,  \beta_i, \beta_{-i})\label{desktop}\\
&&~~~~~~{\rm s.t.~}	\beta_i\in   \Phi^A_i(\beta_{-i}\mid \omega_i)\nonumber\\
&&~~~~~~~~~\int_0^S p(\beta_i(s_i), \beta_{-i}\mid s_i) \omega_i(\beta_i(s_i))
	f(s_i) \,d s_i\geq \max_{b_i\in \beta_i} \omega_i(b_i)q(b_i,\beta_{-i})+c_i.\nonumber
\end{eqnarray}

\subsection{Equilibrium with Information Collection}\label{equus}

We focus throughout on equilibria in which the principals induce their agents to collect information, while leaving open the possibility that other equilibria may also exist.

\begin{definition}\label{cracker}
An {\em equilibrium with information collection} is a pair $(\www,\beta)$ of profiles of remuneration schemes and  bid functions such that for each $i\in I$,
\begin{eqnarray*}
{\rm [\ref{cracker}.1]} &&\beta_i~\in~\Phi^P_i(\bbb_{-i})~~~{\rm and}~~~\omega_i\in\mathcal W_i(\beta_i,\beta_{-i})\\
{\rm [\ref{cracker}.2]} 
&&\Pi_i^P(\omega_i,\beta_i,\beta_{-i}) \ge \Pi_i^P(\tilde \omega_i,\beta_i,\beta_{-i})~~~\forall \tilde \omega_i \in \mathcal W_i(\beta_i,\beta_{-i})\\
{\rm [\ref{cracker}.3]} &&\Pi^P_i(\omega_i,  \beta_i, \beta_{-i})~\ge~\max_{b_i\in B_i}\int_0^S\pi_i(b_i,\beta_i\mid s_i)f(s_i)ds_i.
\end{eqnarray*}		
\end{definition}	

\noindent  Condition [\ref{cracker}.1] is the requirement that each principal $i$ choose a bid function $\beta_i$ that is a best response to the bid functions of the other agents and a remuneration scheme that implements this bid function.  It is implicit in condition [\ref{cracker}.1] that each agent $i$ optimally collects information and bids according to $\beta_i$.     Condition [\ref{cracker}.2] ensures that principal $i$'s  remuneration scheme $\omega_i$  is part of the solution $(\www_i,\beta_i)$ to the principal's problem given by  \eqref{desktop} and hence induces the the bid function $\beta_i$ at a minimum cost.  The final condition  [\ref{cracker}.3] ensures that each principal prefers to induce her agent to collect information.  Notice that, by construction, an equilibrium with information collection is in pure strategies.

\section{Equilibrium Characterization}\label{eagle}

\subsection{The Probability of Winning the Auction}

Our first two results establish the expected properties that an agent is more likely to win the auction the higher is her bid and the lower is her signal.  

\begin{lemma}\label{lem:p_s}
	The probability $p(b_i, \beta_{-i}\mid s_i)$ is increasing in $b_i$.
\end{lemma}

\paragraph{Proof.}
If $\underline{b}_i<\overline{b}_i$, then
$E(\underline{b}_i)\subseteq E(\overline{b}_i)$. Since $\rho_i$ is
positive, monotonicity of the integral in \eqref{sonata} implies that
$p(\underline{b}_i, \beta_{-i}\mid s_i)\leq p(\overline{b}_i,
\beta_{-i}\mid s_i)$.
\hfill\rule{.1in}{.1in}\bigskip

Appendix \ref{gumtree} defines the concepts of an affiliated probability density function and a strictly affiliated probability density function.  When signals are affiliated, the higher is agent $i$'s signal $s_i$, the higher agent $i$ expects others' signals to be.  When bid functions are increasing, as will be the case, this implies that a given bid $b_i$ for bidder $i$ is less likely to win the auction the higher is $i$'s signal $s_i$.  

The following lemma makes this precise.    The proof relies on a conceptually straightforward but lengthy argument, relegated to Appendix \ref{table}, establishing properties of expectations with respect to strictly affiliated densities.  

\begin{lemma}\label{lem:p_v}
	Suppose $\beta_j$ is increasing for every $j\neq i$. 
  If $f$ is strictly affiliated,   $f(\blank\mid s_i)$ has support $[0, S]^{I - 1}$ for   every $s_i$, and $b_i$ is a bid such that  $0 < \mu(E(b_i)) < \mu ([0, S]^{I - 1})$,
	then $p(b_i, \beta_{-i}\mid s_i)$ is strictly decreasing in $s_i$.
\end{lemma}

\paragraph{Proof.}
Suppose that $f$ is strictly affiliated, $f(\blank\mid s_i)$ has
support $[0, S]^{I - 1}$, and $b_i$ is a bid such that
$0 < \mu(E(b_i)) < \mu ([0, S]^{I - 1})$. It
follows from Lemma~\ref{lem:strictaux} in Appendix \ref{table},  with $x$ taken to be $s_{-i}$, $y$ taken to be $s_i$, and $g(x)$ taken to be  $\rho_i(b_i,\beta_{-i}(s_{-i}))$, that
$p(b_i,\beta_{-i}\mid s_i)$ is strictly decreasing in $s_i$ for
every~$b_i$.
\hfill\rule{.1in}{.1in}\bigskip

Now turning to the interaction between bids and signals, we show that if bid functions are increasing, then the probability of winning the auction is a log supermodular function of bids and signals.  

\begin{lemma}\label{lem:p_logsup}
	Suppose $\beta_j$ is increasing for every $j\neq i$ and $f$ is
	affiliated. 
	
	[\ref{lem:p_logsup}.1]   If $\overline{b}_i > \underline{b}_i$ and
	$\overline{s}_i > \underline{s}_i$, then
	\[
	p(\overline{b}_i, \beta_{-i}\mid \overline{s}_i)
	p(\underline{b}_i, \beta_{-i}\mid \underline{s}_i) \geq
	p(\overline{b}_i, \beta_{-i}\mid \underline{s}_i)
	p(\underline{b}_i, \beta_{-i}\mid \overline{s}_i)\,.
	\]

	[\ref{lem:p_logsup}.2]  If $f$ is strictly affiliated, $f(\blank\mid s_i)$ has
	support $[0, S]^{I- 1}$ for every $s_i$, and
	$\underline{b}_i$ and $\overline{b}_i$ are such that
	$0 < \mu(E(\underline{b}_i)) < \mu (E(\overline{b}_i))$,
	then
	\[
	p(\overline{b}_i, \beta_{-i}\mid \overline{s}_i)
	p(\underline{b}_i, \beta_{-i}\mid \underline{s}_i) >
	p(\overline{b}_i, \beta_{-i}\mid \underline{s}_i)
	p(\underline{b}_i, \beta_{-i}\mid \overline{s}_i)\,.
	\]
\end{lemma}

\paragraph{Proof.}\hspace{1in}

[\ref{lem:p_logsup}.1] Let $\overline{b}_i > \underline{b}_i$ and let $\beta_j$ be increasing for every $j\neq i$.  We argue that for every
$\tilde{s}_{-i}$ and $s'_{-i}$, we have%
\[
\rho_i(\overline{b}_i, \beta_{-i}(\tilde{s}_{-i}\vee s'_{-i}))
\rho_i(\underline{b}_i, \beta_{-i}(\tilde{s}_{-i}\wedge s'_{-i})) 
\geq
\rho_i(\overline{b}_i, \beta_{-i}(\tilde{s}_{-i}))
\rho_i(\underline{b}_i, \beta_{-i}(s'_{-i}))\,.
\]
This inequality can fail only if both terms on the right side are positive.  We then note that $\rho_i(\underline{b}_i, \beta_{-i}(\tilde{s}_{-i}\wedge s'_{-i}))\ge \rho_i(\underline{b}_i, \beta_{-i}(s'_{-i}))$.  In addition, 
$\rho_i(\underline{b}_i, \beta_{-i}(s'_{-i}))>0$ implies
$\overline b_i>
\underline b_i\ge \max\{\beta_{-i}(s'_{-i}))\}$, which suffices for $\rho_i(\overline{b}_i, \beta_{-i}(\tilde{s}_{-i}\vee s'_{-i}))=\rho_i(\overline{b}_i, \beta_{-i}(\tilde{s}_{-i}))$ and hence the result.

Since $f$ is affiliated, it follows that, for $\overline{s}_i \geq\underline{s}_i$,
\begin{align*}
	& \rho_i(\overline{b}_i, \beta_{-i}(\tilde{s}_{-i}\vee s'_{-i}))
	f(\tilde{s}_{-i}\vee s'_{-i} \mid \overline{s}_i)
	\rho_i(\underline{b}_i, \beta_{-i}(\tilde{s}_{-i}\wedge s'_{-i}))
	f(\tilde{s}_{-i}\wedge s'_{-i} \mid \underline{s}_i) \geq \\
	& \qquad \rho_i(\overline{b}_i, \beta_{-i}(\tilde{s}_{-i}))
	f(\tilde{s}_{-i} \mid \overline{s}_i)
	\rho_i(\underline{b}_i, \beta_{-i}(s'_{-i}))
	f(s'_{-i} \mid \underline{s}_i)\,.
\end{align*}
Recalling \eqref{sonata} and applying Theorem 2.1 in Karlin \cite{Karlin1980} completes the
proof.

[\ref{lem:p_logsup}.2] This proof reflects similar reasoning but more tedious details.  The statement follows immediately from
Lemma~\ref{lem:logspm_strict} in Appendix \ref{whiteboard}.
\hfill\rule{.1in}{.1in}

\subsection{Continuous Payoffs}

This section first shows that the probability of winning the auction and the  principal's gross {\em interim} payoff are continuous functions of bid functions, and then extends the continuity result to the agent's and principal's payoffs. 

\begin{lemma}\label{country}
	Let $(\beta^n_{-i})_{n}$ denote a sequence of 
	bid functions in $\mathcal{B}_{-i}$. If $(\beta^n_{-i})_n$
	converges to $\beta_{-i}\in \mathcal{B}_{-i}$, then:

[\ref{country}.1]  	$p(b_i, \beta^n_{-i}\mid s_i)$ converges to
	$p(b_i, \beta_{-i}\mid s_i)$ for all $b_i\in B_i$ and all $s_i$.

[\ref{country}.2]  $\pi_i(b_i, \beta^n_{-i}\mid s_i)$ converges to
$\pi_i(b_i, \beta_{-i}\mid s_i)$ for all $b_i\in B_i$ and all $s_i$.

\end{lemma}

\paragraph{Proof.} \hspace{1in}

[\ref{country}.1]	Since $(\beta^n_{-i})_n$ converges to $\beta_{-i}$ in the $L_1$-norm,
	there exists a subsequence $(\beta^{n_{\ell}}_{-i})_{n_{\ell}}$ of $(\beta^n_{-i})_n$ such
	that $\beta^{n_{\ell}}_j(s_j)$ converges to $\beta_j(s_j)$ for
	every~$j\neq i$ and $\mu$-almost every $s_j$ (Aliprantis and Border \cite[Theorem~13.6,
	p.~465]{AandB2006}). Since $B_j$ is finite for every~$j$,
	$\rho_i(b_i, b_{-i})$ is continuous in $b_{-i}$. Therefore, $\rho_i(b_i, \beta^{n_{\ell}}_{-i}(s_{-i}))$ converges to
	$\rho_i(b_i, \beta_{-i}(s_{-i}))$ for $\mu$-almost every $s_{-i}$. By the
	Dominated Convergence Theorem (Aliprantis and Border \cite[Theorem~11.21, p.~415]{AandB2006}),
	it follows that $p(b_i, \beta^{n_{\ell}}_{-i}\mid s_i)$ converges to
	$p(b_i, \beta_{-i}\mid s_i)$. Because these spaces are Hausdorff,
	this completes the proof.  

[\ref{country}.1]  This result follows from an analogous argument.
\hfill\rule{.1in}{.1in}\bigskip

Similar arguments, presented in Appendix \ref{walras}, establish:

\begin{lemma}\label{porpoise}
	Let $(\omega^n_i,  \beta^n)_{n}$ denote a sequence
	of strategies in
	$\mathcal{W}_i\times \mathcal{B}$. If
	$(\omega^n_i,  \beta^n)_n$ converges to
	$(\omega_i, \beta)\in \mathcal{W}_i\times \mathcal{B}$, then:

[\ref{porpoise}.1]   	$\Pi^A_i(\omega^n_i,  \beta^n_i, \beta^n_{-i})$ converges
	to $\Pi^A_i(\omega_i,  \beta_i, \beta_{-i})$.
	
[\ref{porpoise}.2]  $\Pi^P_i(\omega^n_i,  \beta^n_i, \beta^n_{-i})$ converges 	to $\Pi^P_i(\omega_i,  \beta_i, \beta_{-i})$.
		
\end{lemma}

\noindent The result holds regardless of whether the remuneration scheme $\omega_i^n$ implements the bid function $\beta_i^n$ given $\beta^n_{-i}$.  Moreover, it may be that every  $\omega_i^n$ implements the corresponding bid function $\beta_i^n$, but the limit remuneration scheme $\omega_i$ does not implement $\beta_i$ given $\beta_{-i}$.

\subsection{The Agents' Behavior}

Throughout this subsection, we maintain the assumption that the agents collect information, verifying later that this emerges as a consequence of equilibrium behavior.  We show that within the context of this constraint,  for any fixed profile of remuneration schemes chosen by the principals, there exists a collection of increasing, informed bid functions that are mutual best responses---the bid function of each agent $i$ maximizes $i$'s payoff, conditional on collecting information and conditional on the remuneration scheme chosen by principal $i$ and the bid functions of the other agents.  

We initially assume that agents are {\em constrained}  to bid functions that are increasing.    We find a collection of best responses for the agents within this set of functions, and then show that the constraint is not binding.  

 Let $\mathcal B^{+}_i$ denote the set of increasing bid functions.  Notice that since $B_i$ is finite,  every increasing function $\beta_i\colon [0,1]\to B_i$ is a step function, and hence is  	measurable.

\begin{lemma}\label{lem:compactB}
For every~$i$, the set $\mathcal{B}^+_i$ of increasing bid functions is compact.
\end{lemma}

\paragraph{Proof.}
Take a sequence $(\beta^n_i)_n$ of elements of $\mathcal{B}^+_i$. Because these functions are increasing, we can apply the Helly Selection Theorem to conclude there is a subsequence $(\beta^{n_{\ell}}_i)_{n_{\ell}}$ that converges pointwise to some increasing function $\beta_i\in \mathcal{B}^+_i$, and therefore converges $\mu$-almost everywhere.  Because the sequence $(\beta^{n_{\ell}}_i)_{n_{\ell}}$ is uniformly dominated by a constant function, it converges in the $L_1$-norm as well.
\hfill\rule{.1in}{.1in}\bigskip

The next two lemmas show that if we fix a profile of remuneration schemes and constrain agents to choose increasing bid functions, then the agents have a collection of mutual best responses.

\begin{lemma}\label{lem:uhcPhiA}
Given the remuneration scheme
	$\omega_i$ of principal~$i$, agent~$i$'s best response correspondence
	$\Phi^A_i\colon \mathcal{B}^+_{-i}\too \mathcal{B}^+_i$, defined by
	\[
	\Phi^A_i(\beta_{-i}\mid \omega_i) = \arg\max_{\beta_i\in
		\mathcal{B}^+_i} \Pi^A_i(\omega_i,  \beta_i, \beta_{-i})\,,
	\]
	is upper hemicontinuous and has nonempty compact values.
\end{lemma}

\paragraph{Proof.}
Lemma \ref{porpoise}.1 ensures that the function $\Pi^A_i(\omega_i,  \beta_i, \beta_{-i})$ is continuous.  Lemma \ref{lem:compactB} ensures that the set $\mathcal B^+_{-i}$ is compact.	The result is then a straightforward application of the Berge Maximum
	Theorem (Aliprantis and Border \cite[Theorem~17.31, p.~570]{AandB2006}).
\hfill\rule{.1in}{.1in}\bigskip

\begin{lemma}\label{lem:agents_fp}
	Let $\omega\in \mathcal{W}$ denote a
	profile of principals' remuneration schemes. The product
	correspondence $\Phi^A\colon \mathcal{B}^+\too \mathcal{B}^+$ of induced
	best responses of all agents, given by
	\[
	\Phi^A(\beta\mid \omega) = \times_i \Phi^A_i(\beta_{-i}\mid
	\omega_i)\,,
	\]
	has a fixed point.
\end{lemma}

\paragraph{Proof.}
By Lemma~\ref{lem:compactB} and Lemma A.16 of Reny \cite[p.~542]{Reny2011}, the product set $\mathcal{B}^+=\times_i
\mathcal{B}^+_i$ is an absolute retract. By Lemma~\ref{lem:uhcPhiA} and 
Aliprantis and Border \cite[Theorem~17.28, p.~568, Theorem~17.10, p.~561]{AandB2006},  the correspondence $\Phi^A$
has closed graph. Further, if $\beta\in \mathcal{B}^+$ and $\beta'\in
\Phi^A(\beta)$ is any point in the image of $\Phi^A$ at $\beta$,
then the map $h\colon \Phi^A(\beta)\times [0,1]\to \Phi^A(\beta)$,
defined as
\[
h(\tilde{\beta}, \alpha)(s) =
\begin{cases}
	\tilde{\beta}(s) & \text{if } I^{-1} \sum_i s_i < (1-2\alpha)S
	\text{ and } \alpha\leq 0.5 \\
	\max\{\tilde{\beta}(s), \beta'(s)\} & \text{if } I^{-1}
	\sum_i s_i\geq |(1-2\alpha)S| \\
	\beta'(s) & \text{if } I^{-1} \sum_i s_i < (2\alpha-1)S \text{
		and } \alpha> 0.5
\end{cases}
\]
is a homotopy that continuously takes any point $\tilde{\beta}$ of 	$\Phi^A(\beta)$ to $\beta'$. Therefore, $\Phi^A$ is contractible-valued. An application of the  Eilenberg and Montgomery 	Fixed Point Theorem (Eilenberg and Montgomery \cite[Theorem~1]{EM1946}) completes the proof.
\hfill\rule{.1in}{.1in}\bigskip

We now show that  agent~$i$ will always have an increasing bid function that is a best response in the set of all bid functions.  This ensures that  the collection of best responses we have found when restricting agents to increasing bid functions remain best responses without this restriction.

\begin{lemma}\label{lem:monotoneBR}
Let $\beta_{-i}$ denote a profile of increasing bid functions of agents other than $i$ and let $\omega_i\in \mathcal{W}_i$ denote principal~$i$'s remuneration scheme. If 	$\gamma_i\colon [0,S]\to B_i$ is a measurable function such that
\[
\Pi_i^A(\omega_i,  \gamma_i, \beta_{-i}) \geq \Pi_i^A(\omega_i,  \gamma'_i, \beta_{-i})
\]
for every measurable function $\gamma'_i\colon [0,S]\to B_i$, 	then there exists an increasing function $\beta_i\colon [0,S]\to B_i$ such that
\[
\Pi_i^A(\omega_i,  \beta_i, \beta_{-i}) \geq \Pi_i^A(\omega_i,  \gamma_i, \beta_{-i})\,.
\]
\end{lemma}

\paragraph{Proof.}
Let $\Psi_i\colon [0,S]\too B_i$ denote the correspondence of optimal bids for each value $s_i$, that is, $\Psi_i$ is the correspondence defined by
\[
\Psi_i(s_i) = \arg\max_{b_i\in B_i} p(b_i, \beta_{-i}\mid s_i) 	\omega_i(b_i).
\]
Because $B_i$ is finite, $\Psi_i(s)$ is nonempty for every $s_i\in 	[0,S]$. Furthermore, the selection $\psi_i\colon [0,S]\to B_i$, 	given by%
\[
\psi_i(s_i) = \max \Psi_i(s_i)
\]
is also well-defined and measurable. We now prove by contradiction that $\psi_i$ is increasing. Suppose this is not the case, so there exists $\overline{b}_i > \underline{b}_i$ and $\overline{s}_i > \underline{s}_i$ such that $\psi_i(\overline{s}_i) = \underline{b}_i$ and $\psi_i(\underline{s}_i) = \overline{b}_i$.  The optimality 	of $\overline{b}_i$ at $\underline{s}_i$ implies that
\[
p(\barb_i,\bbb_{-i}\mid \rabs_i)\www_i(\barb_i)\ge p(\rabb_i,\bbb_{-i}\mid \rabs_i)\www_i(\rabb_i).
\]	
Lemma  \ref{lem:p_logsup} then  implies that
\[
p(\barb_i,\bbb_{-i}\mid \bars_i)\www_i(\barb_i)\ge p(\rabb_i,\bbb_{-i}\mid \bars_i)\www_i(\rabb_i),
\]	
which implies that $\barb_i\in \Psi_i(\overline s_i)$, contradicting the assumption that $\underline{b}_i$ was the greatest best response for agent~$i$ at $\overline{s}_i$.
\hfill\rule{.1in}{.1in}\bigskip	

\noindent The following proposition provides a summary of Lemmas \ref{lem:compactB}-\ref{lem:monotoneBR}.

\begin{proposition}\label{trill}
	Let $\www\in \mathcal W$ be a profile of remuneration schemes.  Then there exists a profile of increasing  bid functions $\beta\in \mathcal B^+$ such that each $\beta_i$ is a best response for agent $i$ to $\beta_{-i}$ given $\www_i$.
\end{proposition}	

\noindent  Proposition \ref{trill} holds for all profiles of remuneration schemes $\www\in \mathcal W$.   Lemma \ref{sand} in  the next section shows that we can take equilibrium remuneration schemes to be decreasing in bids.

\subsection{The Principals' Behavior}\label{lights}

It is helpful to expand the payoff expressions in \eqref{desktop} to represent principal $i$'s problem as choosing a bid function $\beta_i$ and remuneration scheme $\www_i$  to solve
\begin{align}
&\max_{\beta_i,\omega_i}\int_0^S\left[\pi_i(\beta_i(s_i),\beta_{-i}\mid s_i)
-p(\bbb_i(s_i),\bbb_{-i}\mid s_i)\www_i(\bbb_i(s_i))\right]f(s_i)ds_i\label{eric}\\
&~~~~~~~{\rm s.t.~}p(\bbb_i(s_i),\bbb_{-i}\mid s_i)\www_i(\bbb_i(s_i))
~\ge~
p(b_i,\bbb_{-i}\mid s_i)\www_i(b_i)~~~~\forall s_i, b_i,\label{jack}\\
&~~~~~~~~~~~\int_0^Sp(\bbb_i(s_i),\bbb_{-i}\mid s_i)\www_i(\bbb_i(s_i))f(s_i)ds_i
~\ge~\max_{b_i\in B_i} \int_0^Sp(b_i,\bbb_{-i}\mid s_i)\www_i(b_i)f(s_i)ds_i+c_i.\label{ginger}
\end{align}
The bidding constraints \eqref{jack}  ensure that agent $i$ finds it optimal to place the bids prescribed by $\beta_i$.   Constraint \eqref{ginger} is the requirement that agent $i$'s payoff from collecting information and bidding accordingly must equal at least the payoff the agent can get by ignoring information (saving the cost $c_i$) and choosing some bid $b_i$.  Call this the information constraint.

We assume that the principal induces an increasing bid function.  Lemma \ref{lem:monotoneBR} establishes that this imposes no limitations, in the sense that the agent always has an increasing best response.  

A straightforward argument gives:

\begin{lemma}\label{zebra}
	In equilibrium, the information constraint \eqref{ginger} binds.
\end{lemma}

\paragraph{Proof.}   It is clear from \eqref{jack} that proportional positive changes in the remuneration scheme $\www_i$ preserve the bidding constraints.  If the information constraint \eqref{ginger} is satisfied but does not bind,  then there is some value $\lambda<1$ such that the remuneration schedule $\lambda \www_i$ preserves the bidding constraints and hence implements the same bidding behavior, while preserving the information constraint and lowering the principal's cost, for a net gain.   
\hfill\rule{.1in}{.1in}\bigskip

\noindent The implication of this result is that the agent's equilibrium payoff equals the sum of the expected payment of the best uninformed bid and the cost of information.

We next confirm the expected result that there is no loss in taking equilibrium remuneration schemes to be decreasing.  Let
\[
\essinf \beta = \sup \{ b\colon \beta(s_i)\geq b \text{ for $\mu$-almost every } s_i\}.
\]

\begin{lemma}\label{sand}
Let $\beta$ denote a profile of increasing bid functions in the agents' game such that for every $i,j\in I$
\begin{equation}\label{wingback}
\essinf \beta_i = \essinf \beta_{j}\,,
\end{equation}
Then there exists a profile of decreasing remuneration 	schemes $\omega\in \mathcal{W}$ such that $\beta_i$ is a best response for agent~$i$ given $\beta_{-i}$ and each $\www_i$ implements $\beta_i$ at minimum cost to the principal.
\end{lemma}

\noindent The proof, contained in Section \ref{piper}, is constructive.   The argument is simplified by noting that agent $i$'s incentives depend on the bid functions $\beta_{-i}$, but not on the remuneration schemes that induce these bid functions.  We can thus examine each principal-agent pair $i$ independently.  The intuition is then that remuneration schemes must be decreasing, since agent $i$ will never submit a bid $\rabb_i$ if bid $\barb_i>\rabb_i$ provides both a higher probability of winning the auction (as it must, from Lemma \ref{lem:p_s}) and a higher payment conditional on winning.   The construction in the proof reveals that the minimum-cost remuneration scheme inducing $\beta_i$ is proportional to $c_i$.

\begin{remark}\label{cabinet}
There is a continuous bijection between the set of increasing bid functions $\mathcal B_i^+$ and a subset of $\mathbb R^{|B_i|-1}$.  This bijection identifies the bid function $\beta_i\in \mathcal B_i^+$ with the vector $s_i=(s_i^1,\ldots, s_i^{|B_i|-1})$, where $[s_i^{k},s_i^{k+1})$ is the interval of signals on which agent $i$ submits bid $b_i^k$, that is,%
\footnote{Bid $b_i^0$ is submitted on the interval $[0,s_i^1)$ and bid $b_i^{|B_i|-1}$ is submitted on the interval $[s^{|B_i|-1}_i,S]$.}
\begin{equation}\label{melody}
	s_i\in [s_i^k,s_i^{k+1})\implies \beta_i(s_i) = b_i^k.
\end{equation}
We can thus view an increasing  bid function $\beta_i$ as an element of the compact set 
\[
\{(s_i^1,\ldots, s_i^{|B_i|-1})\in [0,S]^{|B_i|-1}\colon s_i^{k}\le s_i^{k+1},~ k=1,\ldots, |B_i|-1\}.
\]
We simplify the notation by continuing to refer to this set as $\mathcal B_i^+$ and its elements as $\beta_i$, counting on the context to make clear that we are now thinking of an element of $\mathbb R^{|B_i|-1}$ (rather than an equivalent set of measurable functions).  \hfill\rule{.1in}{.1in}
\end{remark}

For each increasing bid function $\beta_i$, the cheapest remuneration scheme $\www_i$ that induces agent $i$ to implement $\beta_i$ is ``essentially unique,'' meaning that $\www_i(b_i^k)$ is uniquely determined for all bids $b_i^k$ that are placed with positive probability.  The payments attached to bids that are placed with zero probability may take any value between zero and an upper bound ensuring that the agent never strictly prefers to place such a bid.  These bonuses can be chosen so that the remuneration scheme is decreasing.  

To establish this, the following lemma pins down the relative payments associated with $\www_i$, after which it is a straightforward observation that the payment level is set so that the information constraint \eqref{ginger} binds.

\begin{lemma}\label{wasp}
Fix an increasing bid function $\beta_i$, i.e., fix a collection of signals $(s_i^1,\ldots, s_i^{{|B_i|-1}})$ satisfying \eqref{melody}, under which each $b_i\in B_i$ is placed with positive probability.  Then the incentive constraints \eqref{jack} hold if and only if the collection of payments $(\www(b_i^0),\ldots, \www(b_i^{|B_i|-1}))$ satisfies,  for each $k=0,\ldots, {|B_i|}-2$,
\begin{equation}\label{disk}
p(b_i^k,\bbb_{-i}\mid s_i^{k+1})\www(b_i^k) = p(b_i^{k+1},\bbb_{-i}\mid s_i^{k+1})\www(b_i^{k+1}).
\end{equation}
If some bids a placed with zero probability, then \eqref{disk} holds for the (consecutively renumbered) bids placed with positive probability.
\end{lemma}

\paragraph{Proof.}  Suppose all bids are placed with positive probability.  Equation \eqref{disk} ensures that an agent receiving signal $s_i^{k+1}$ is indifferent between bids $b^k_i$ and bid $b^{k+1}_i$.  Because the function $p(b_i,\beta_{-i}\mid s_i)$ is continuous in $s_i$ (cf. \eqref{sonata}), this is a necessary condition for the bidding constraints \eqref{jack} to be satisfied.  

 To verify that it suffices, it is enough to show that for any $\rabs_i<s_i^{k+1}<\bars_i$, we have
\begin{eqnarray*}
	p(b_i^k,\bbb_{-i}\mid \rabs_i)\www_i(b_i^{k})&\ge&	p(b_i^{k+1},\bbb_{-i}\mid \rabs_i)\www_i(b_i^{k+1})\\
	p(b_i^k,\bbb_{-i}\mid \bars_i)\www_i(b_i^{k})&\le&	p(b_i^{k+1},\bbb_{-i}\mid \bars_i)\www_i(b_i^{k+1}).
\end{eqnarray*}	 
These are the statements that if signal $s_i^{k+1}$ renders the agent indifferent between bids $b_i^k$ and $b_i^{k+1}$, then lower signals $\rabs_i$ induce a preference for $b_i^k$, and higher signals $\bars_i$ induce a preference for $b_i^{k+1}$.  Using the indifference condition 
$p(b_i^k,\bbb_{-i}\mid s_i^{k+1})\www_i(b_i^{k})=p(b_i^{k+1},\bbb_{-i}\mid s_i^{k+1})\www_i(b_i^{k+1})$, we can write these as 
\begin{eqnarray*}
	p(b_i^k,\bbb_{-i}\mid \rabs_i)p(b_i^{k+1},\bbb_{-i}\mid s_i^{k+1})&\ge&	p(b_i^{k+1},\bbb_{-i}\mid \rabs_i)p(b_i^k,\bbb_{-i}\mid s_i^{k+1})\\
	p(b_i^k,\bbb_{-i}\mid \bars_i)p(b_i^{k+1},\bbb_{-i}\mid s_i^{k+1})&\le&	p(b_i^{k+1},\bbb_{-i}\mid \bars_i)p(b_i^k, \bbb_{-i}\mid s_i^{k+1}),
\end{eqnarray*}	
each of which follows from the log supermodularity of $p$ established in Lemma \ref{lem:p_logsup}.  The argument for cases in which some bids are played with zero probability is analogous.
\hfill\rule{.1in}{.1in}\bigskip

\noindent Since $k$ ranges from $0$ to ${|B_i|-2}$, condition \eqref{disk} gives  us ${|B_i|-1}$ linear equations and ${|B_i|}$ payments.  Equation \eqref{disk} thus sets the relative values of the payments to the various bids.  

The second step is to set the level of payments, using the information gathering constraint.  
Fix a collection of payments $(\www_i(b_i^0),\ldots,\www_i(b_i^{|B_i|-1}))$ satisfying  \eqref{disk}.  Scaling the collection $(\www_i(b_i^0),\ldots,\www_i(b_i^{|B_i|-1}))$ up or down preserves the bidding constraints \eqref{jack}, and indeed allows one to realize all the remunerations schemes that satisfy these constraints.  Since the principal's payoff is strictly decreasing in the scaling factor, the optimal remuneration scheme sets the unique scaling factor for which the information constraint \eqref{ginger} binds.  

The following proposition provides a summary Lemmas \ref{zebra}--\ref{wasp}.

\begin{proposition}\label{turkey}
Let $\beta\in \mathcal B^+$ be a profile of  increasing bid functions satisfying \eqref{wingback}.  Then for each principal $i$, there is an essentially unique remuneration scheme $\www_i$ that minimizes the cost of inducing agent $i$ to execute bid function $\beta_i\in \mathcal B^+_i$.  The scheme $\www_i$ is decreasing and causes the information constraint to bind.   	
\end{proposition}

\noindent   Given a profile of  increasing bid functions satisfying \eqref{wingback},  we refer to the essentially unique, cheapest remuneration scheme that induces the agent to collect information and implement bid function $\beta_i$ as  $\www_i(\beta_i,\beta_{-i})$.     
There is also a unique remuneration scheme applicable when principal $i$ does not induce agent $i$ to collect information, in which the principal makes no payment to the agent, while instructing the agent to choose the optimal uninformed bid.

For future use, we find it helpful to establish a necessary condition for a pair $(\www_i,\beta_i)$ to be optimal for principal $i$.
We say that the  remuneration scheme $\www_i$ is {\em optimal conditional on $\beta_i$ given $\beta_{-i}$} if it solves the version of the maximization problem \eqref{eric}--\eqref{ginger} in which the bid function is exogenously fixed at $\beta_i$.     

\begin{lemma}\label{cookie}
	A necessary condition for the remuneration scheme $\tilde \www_i$  to be optimal conditional on $\beta_i$ given $\beta_{-i}$ is that 
	there exist no alternative remuneration scheme $\www_i$ satisfying
	\begin{eqnarray}
\int_0^Sp(\bbb_i(s_i),\bbb_{-i}\mid s_i)\www_i(\bbb_i(s_i))f(s_i)ds_i&>&\int_0^Sp(\bbb_i(s_i),\bbb_{-i}\mid s_i)\tilde \www_i(\bbb_i(s_i))f(s_i)ds_i~~~~~~~~\label{tuba}\\
p(\bbb_i(s_i),\bbb_{-i}\mid s_i)\www_i(\bbb_i(s_i))
	&\ge&
	p(b_i,\bbb_{-i}\mid s_i)\www_i(b_i)~~~~\forall s_i, b_i\label{bluejeans}\\
\max_{b_i\in B_i} \int_0^Sp(b_i,\bbb_{-i}\mid s_i)\www_i(b_i)f(s_i)ds_i+c_i&\le&
	\int_0^Sp(\bbb_i(s_i),\bbb_{-i}\mid s_i)\tilde \www_i(\bbb_i(s_i))f(s_i)ds_i.
	\label{oboe}
\end{eqnarray}
	
\end{lemma}

\paragraph{Proof.}
Fix a bid function $\beta_i$ and let $\tilde \www_i$ be a candidate  remuneration scheme that is optimal conditional on $\beta_i$ given $\beta_{-i}$.  Then $\tilde \www_i$ satisfies the incentive constraints \eqref{jack} and (from Lemma \ref{zebra}) satisfies the information constraint \eqref{ginger} with equality.   The informed agent's expected payment under $\tilde \www_i$ is given by the right side of \eqref{tuba}.  

Now suppose there exists an alternative remuneration scheme $\www_i$ that also implements the bid function $\bbb_i$ (condition \eqref{bluejeans}), pays the agent {\em more} than $\tilde \www_i$ (inequality \eqref{tuba}) and satisfies \eqref{oboe}.  Combining \eqref{tuba} and \eqref{oboe}, the alternative $\www_i$ satisfies
\begin{eqnarray*}
	\max_{b_i\in B_i} \int_0^Sp(b_i,\bbb_{-i}\mid s_i)\www_i(b_i)f(s_i)ds_i+c_i&\le&
	\int_0^Sp(\bbb_i(s_i),\bbb_{-i}\mid s_i)\tilde \www_i(\bbb_i(s_i))f(s_i)ds_i	\\
	&<& \int_0^Sp(\bbb_i(s_i),\bbb_{-i}\mid s_i) \www_i(\bbb_i(s_i))f(s_i)ds_i,
\end{eqnarray*}	
Hence, there is now slack in the information constraint \eqref{ginger}, because remuneration scheme $\www_i$ pays an informed bidder more than $\tilde \www_i$ (from \eqref{tuba}) but does not offer a higher payment to an  uninformed bidder (from \eqref{oboe}).   Then there is a value $\lambda<1$ for which the remuneration scheme  $\lambda \www_i$  causes \eqref{ginger} to hold with equality.  The remuneration scheme $\lambda\omega_i$ gives us a solution to \eqref{eric}--\eqref{ginger} that preserves the bid function and reduces the payment to an uninformed bidder and hence the payoff to the agent (given by the payment to an uninformed bidder plus the information cost $c_i$), which is an improvement for the principal. 
\hfill\rule{.1in}{.1in}

\bigskip

\section{Equilibrium Bidding}\label{blight}

Our attention now turns to equilibrium bids.  We take the perspective of an analyst who examines auction outcomes, but does not recognize the agency relationship behind these outcomes.  We assume that the analyst can observe the principals' bid functions (recognizing that in practice, these would have to be estimated), which emerge from an equilibrium with information collection.  The analyst compares principal $i$'s bid function $\beta_i$ to the best response to $\beta_{-i}$ of a principal bidding on her own behalf.       

We assume throughout this section that we are examining an equilibrium with information collection, and that \eqref{wingback} is satisfied.  Section \ref{exist} establishes the existence of such an equilibrium and verifies that \eqref{wingback} will hold.

\subsection{Distorted Bids}

This subsection culminates with the conclusion that the analyst will detect underbidding at low bids and overbidding at high bids.  Our results are sharpest when an uninformed bidder has a unique optimal bid.  
In particular, suppose there is a unique bid $\hat b_i$ that is the optimal bid for agent $i$ when not collecting information.   Then in the eyes of the analyst, agent $i$ will underbid when placing bids less than $\hat b_i$ and overbid when placing bids higher than $\hat b_i$.   We cannot preclude the possibility that an uninformed bidder may have multiple optimal bids, and our formal statements allow this.  However, we expect such cases to be exceptions.  We accordingly often couch our intuition in terms of a unique optimal uninformed bid.

We first identify the analyst's benchmark for comparison.   
Let  $\beta_{-i}$ be a profile of increasing bid functions of agents other than~$i$, and define the following  correspondence: 
\[
{\rm B}_i^{auc}(\beta_{-i}) = \arg\max_{\beta_i\in \mathcal{B}_i^+}
\int_{[0,S]} \pi_i(\beta_i(s_i), \beta_{-i}\mid s_i) f(s_i) \,ds_i.
\]
The correspondence ${\rm B}_i^{auc}$ identifies the bid functions that would maximize the payoff of principal $i$ if she faced no agency problem and could costlessly observe the signal $s_i$ and submit a corresponding bid.  The superscript  serves as a reminder that only auction (and not agency) considerations lie behind this bid function.

One option open to the principal is to induce the agent to submit the bids ${\rm B}_i^{auc}(\beta_{-i})$.   However, it is apparent from \eqref{oboe} that the agent's hidden information-gathering decision allows the agent to earn rent, and the amount of this rent depends on the bids the agent is induced to place.  The principal may thus ``distort'' the bids she induces away from ${\rm B}_i^{auc}(\beta_{-i})$ in order to reduce the rent paid to the agent.  

It is an immediate corollary of the following lemma that the correspondence ${\rm B}_i^{auc}$ is single-valued.

\begin{lemma}\label{dead}
Let ${\rm B}_{i,s_i}^{auc}\colon \mathcal{B}_{-i}^+\times [0,S]\to \mathcal{B}_i^+$ denote the \emph{interim} 	correspondence of maximizers given by
	\[
	{\rm B}_{i,s_i}^{auc}(\beta_{-i}\mid s_i) = \arg\max_{b_i\in B_i}
	\pi_i(b_i, \beta_{-i}\mid s_i)\,.
	\]
	The correspondence ${\rm B}^{auc}_{i,s_i}(\beta_{-i}\mid s_i)$, is single-valued and increasing in $s_i$ for
	$\mu$-almost every~$s_i$.
\end{lemma}

\paragraph{Proof.}
Suppose that ${\rm B}^{auc}_{i,s_i}(\beta_{-i}\mid s_i)$ is multi-valued on  a set $E\subseteq [0,S]$ with $\mu(E) >
	0$. Because the set of bids $B_i$ is finite, there are two bids
	$b_i,b'_i\in B_i$, with $b_i\neq b'_i$, such that
	$b_i, b'_i\in {\rm B}_{i,s_i}^{auc}(\beta_{-i}\mid s_i)$ for every
	$s_i\in E'\subseteq E$ with $\mu(E')>0$. We may assume that
	$b_i< b'_i$. There exist two signals
	$\underline{s}_i, \overline{s}_i\in E'$ such that
	$\underline{s}_i < \overline{s}_i$. By the strict single crossing
	assumption \eqref{liszt}, we have
	\[
	\pi_i(b'_i, \beta_{-i}\mid \underline{s}_i) \geq \pi_i(b_i,
	\beta_{-i}\mid \underline{s}_i)
	\quad \Longrightarrow \quad
	\pi_i(b'_i, \beta_{-i}\mid \overline{s}_i) > \pi_i(b_i,
	\beta_{-i}\mid \overline{s}_i)\,,
	\]
	which contradicts the fact that $b_i \in {\rm B}_{i,s_i}^{auc}(\beta_{-i}\mid
	\overline{s}_i)$.
\hfill\rule{.1in}{.1in}\bigskip

Let   $\beta_i^{auc}$ be  the unique (Lemma \ref{dead}) bid function that would be optimal for a principal with costly access to information and no agency problem.  
As in \eqref{melody}, let  
$s_i^{auc,k}=\min\{s_i\colon \beta_i^{auc}(s_i)=b_i^{k}\}$
be the signal at which the bid function $\beta_i^{auc}$ switches from bid $b_i^{k-1}$ to bid $b_i^{k}$.    Let  $s_i^{*,k}$ be analogously defined for a bid function $\beta_i^*$.   

\begin{proposition}\label{coda}
Let $\beta^*$ be a profile of equilibrium bid functions.

[\ref{coda}.1]   Let $\hat b_i^{\rabk}$ and $\hat b_i^{\overline k}$ be the 	smallest and largest (respectively) optimal uninformed bid for bidder $i$.  
 Then 
	\begin{eqnarray*}
		0<k\le \rabk~~~~~~~~&\implies &s^{*,k} >  s_i^{{auc,k}}\\
		\bark< k\le |B_i|-1	&\implies &s^{*,k}<s_i^{auc,k}.
	\end{eqnarray*}	
	
[\ref{coda}.2]  	 Let $\hat b_i^{\rabk}$ and $\hat b_i^{\overline k}$ with $\bark>\rabk+1$ be  optimal uninformed bids for bidder $i$ and suppose no $b_i^k$ with $\rabk<k<\bark$ is an optimal uninformed bid.  Then there exists a $\tilde k$ with $\rabk<\tilde k<\bark$ such that 
\begin{eqnarray*}
	\rabk<k\le \tilde k&\implies &s^{*,k} <  s_i^{{auc,k}}\\
	\tilde k< k\le \bark	&\implies &s^{*,k}>s_i^{auc,k}.
\end{eqnarray*}	
	
\end{proposition}	

\bigskip

\noindent  Proposition \ref{coda}.1  indicates that there is a bid $\hat b^{\bark}$ such that an analyst will evaluate bidder $i$ as overbidding at higher bids, in that the observed signal cutoffs for each higher bid are smaller than the best-response signals.  Bidder $i$ is underbidding at lower bids ($k\le \rabk$), in that the observed signal cutoffs for each lower bid are larger than the best-response signals.   Proposition \ref{coda}.2 deals with intermediate bids.

\paragraph{Proof.}
[\ref{coda}.1]  Fix the essentially uniquely optimal (from Proposition \ref{turkey}) remuneration scheme $\www_i^*$ inducing the bid function $\beta_i^*$.   Suppose for some $k>\bark$ (with a similar argument for $k< \rabk$) we have $s_i^{*,k}\ge  s_i^{auc,k}$.  Then one can increase the payments $\www_i(b_i^{k}),\ldots, \www_i(b_i^{|B_i|-1})$ so as to decrease $s_i^{*,k}$ while holding fixed all of the other cutoffs.  This increases the agent's payoff, introducing slack into the constraint \eqref{oboe}.    Lemma \ref{cookie} ensures that the entire payment scheme can then be reduced, thereby reducing the payment to the agent.  

The decrease in $ s_i^{*,k}$ affects the principal's gross {\em ex ante} payoff.  However, the cutoffs $(s_i^{auc,1},\ldots, s_i^{auc,{|B_i|-1}})$ maximize the gross {\em ex ante} payoff, and $s_i^{*,k}\ge s_i^{auc,k}$.  If $ s_i^{*,k}>s_i^{auc,k}$, then replacing  $s_i^{*,k}$ with $s_i^{auc,k}$ increases the principal's gross {\em ex ante} payoff, and hence the principal's payoff \eqref{eric} clearly increases.  If $ s_i^{*,k}=s_i^{auc,k}$, the derivative of the principal's gross {\em ex ante} payoff with respect to $s_i^k$ at $s_i^{*,k}$ must be zero.  Decreasing $s_i^k$ thus imposes a second-order loss on the principal's gross {\em ex ante} payoff while inducing a first-order reduction in the cost of the agent, and hence the principal's payoff \eqref{eric} increases.

[\ref{coda}.2]  Fix $\hat b_i^{\rabk}$ and $\hat b_i^{\overline k}$ with $\bark>\rabk+1$.  If the result fails, then there exists $k$ with $\rabk<k<\bark$ such that $s^{*,k} \ge  s_i^{{auc,k}}$ and $s^{*,k+1} \le  s_i^{{auc,k+1}}$.  Then increasing the payment $\omega_i(k)$ increases the agent's payoff, introducing slack into the constraint \eqref{oboe}.  Lemma \ref{cookie} ensures that the entire payment scheme can then be reduced.  As in the previous case, we have either an increase or at worst a second-order decrease in the principal's gross {\em ex ante} expected payoff, and hence hence the principal's payoff \eqref{eric} increases.
\hfill\rule{.1in}{.1in}

\bigskip

To see the intuition behind Proposition \ref{coda}, fix the best-response bid function $ \bbb_i^*$ and consider the simple case in which  the uniformed bidder finds bid $b_i^{\hat k}$ uniquely optimal.  Then note that  marginal variations in $\www_i^k$ for values of $k\neq \hat k$  do not affect the payoff of an uninformed bidder.  Hence, beginning with the best-response bid function $\bbb_i^{auc}$, marginal increases in all payments other than $\www_i^{\hat k}$ induce adjustments in the bidding cutoffs that have only  second-order effects on the principal's payoff, while increasing the expected payoff of an informed bid and leaving the expected payoff of uninformed bid unchanged.  This introduces slack in the agent's information constraint, allowing a reduction in all payments that gives a first-order increase in the principal's expected payoff.  Formally:

\begin{corollary}\label{history}
	Suppose that $\beta_{-i}$ is a profile of increasing bid functions of agents other than~$i$, let  $(\omega_i^*,\beta_i^*)$ be a best response for principal-agent pair~$i$ to $\beta_{-i}$, and suppose that the uninformed agent $i$ has a unique optimal bid $\hat b_i$.   Then for each bid $k=1,\ldots, {|B_i|-1}$, we have
	\begin{eqnarray}
	b_i^k\le \hat	b_i
		&\Longrightarrow&
		s_i^{*,k}> s_i^{auc,k}\label{picture1}\\
b_i^k>\hat b_i
		&\Longrightarrow&
		s_i^{*,k}< s_i^{auc,k}.\label{picture2}
	\end{eqnarray}
\end{corollary}

\noindent  Statement  \eqref{picture1} addresses case in which agent $i$ will appear to be underbidding.
The principal's optimal bid function $\beta_i^*$ switches to bid $b_i^k$  at a signal that is larger than $s_i^{auc,k}$.    An analyst who neglects the agency relationship will assess this as a case of underbidding.
Principal $i$ optimally induces bid $b_i^{k-1}$ on the interval $(s_i^{auc,k},s_i^{*,k})$, while a best response to $\beta_{-i}$ in the absence of agents considerations calls for bid $b_i^k$.  

\begin{figure}[t]
\begin{tikzpicture}[
	x=1.23cm, y=1cm, font=\small, 
	old/.style={draw=black!28, line width=.65pt},
	new/.style={draw=orange!70!red, line width=.85pt},
	old guide/.style={draw=black!28, densely dashed, line width=.4pt},
	new guide/.style={draw=black!75, densely dashed, line width=.4pt},
	old dot/.style={draw=black!28, fill=black!28, line width=.6pt},
	new dot/.style={draw=orange!70!red, fill=orange!70!red, line width=.7pt}
	]
	\foreach \j/\s/\t/\h in {
		1/.60/.90/.8,
		2/1.35/1.65/1.6,
		{\hat{k}-1}/2.90/3.20/2.8,
		{\hat{k}}/4.10/4.40/3.6,
		{\hat{k}+1}/5.60/5.30/4.4,
		{K-1}/7.25/6.95/5.6,
		K/8.20/7.90/6.4
	}{
		\draw[old guide] (\s,0) -- (\s,\h);
		\draw[new guide] (\t,0) -- (\t,\h);
		\node[below, text=black!40, inner sep=2pt]
		at (\s,-.04) {$s_i^{auc,\j}$};
		\node[below, inner sep=2pt]
		at (\t,-.57) {$s_i^{*,\j}$};
	}
	\draw[new guide] (8.90,0) -- (8.90,6.4);
	
	\foreach \a/\b/\h in {
		0/.60/0, .60/1.35/.8, 1.35/2.00/1.6,
		2.90/4.10/2.8, 4.10/5.60/3.6, 5.60/5.90/4.4,
		7.25/8.20/5.6, 8.20/8.90/6.4
	}{
		\draw[old] (\a,\h) -- (\b,\h);
	}
	\foreach \x/\lo/\hi in {
		.60/0/.8, 1.35/.8/1.6,
		4.10/2.8/3.6, 5.60/3.6/4.4, 8.20/5.6/6.4
	}{
		\path[old dot,fill=white] (\x,\lo) circle[radius=1.5pt];
		\path[old dot] (\x,\hi) circle[radius=1.5pt];
	}
	\foreach \x/\y in {2.90/2.8,7.25/5.6}{
		\path[old dot] (\x,\y) circle[radius=1.5pt];
	}
	
	\draw[->, line width=.55pt] (0,0) -- (9.30,0)
	node[right, inner sep=2pt] {$s_i$};
	\draw[->, line width=.55pt] (0,0) -- (0,7.05)
	node[above, inner sep=2pt] {$b_i$};
	
	\foreach \j/\h in {
		0/0,1/.8,2/1.6,{\hat{k}-1}/2.8,{\hat{k}+1}/4.4,{K-1}/5.6,K/6.4
	}{
		\node[left, inner sep=4pt] at (0,\h) {$b_i^{\j}$};
	}
	\node[left, draw, rounded corners=3pt, inner sep=3pt]
	at (-.07,3.6) {$b_i^{\hat{k}}$};
	
	\foreach \h in {2.2,5.0}{
		\node at (-.27,\h) {$\vdots$};
	}
	\node[below, inner sep=2pt] at (8.90,-.04) {$S$};
	
	\foreach \a/\b/\h in {
		0/.90/0, .90/1.65/.8, 1.65/2.00/1.6,
		3.20/4.40/2.8, 4.40/5.30/3.6, 5.30/5.90/4.4,
		6.95/7.90/5.6, 7.90/8.90/6.4
	}{
		\draw[new] (\a,\h) -- (\b,\h);
	}
	\foreach \x/\y in {
		0/0,1.65/.8,4.40/2.8,4.40/3.6,5.30/4.4,
		6.95/5.6,7.90/6.4,8.90/6.4
	}{
		\path[new dot] (\x,\y) circle[radius=1.5pt];
	}
	\foreach \x/\y in {
		.90/0,.90/.8,1.65/1.6,3.20/2.8,5.30/3.6,7.90/5.6
	}{
		\path[new dot,fill=white] (\x,\y) circle[radius=1.5pt];
	}
	
	\foreach \x/\h in {2.30/2.2,6.35/5.0}{
		\node at (\x,\h) {$\cdots$};
		\node at (\x,-.25) {\textcolor{black!28}{$\cdots$}};
		\node at (\x,-.80) {$\cdots$};
	}
\end{tikzpicture}
\caption{Illustration of Corollary \ref{history}. {\em  The optimal uniformed bid is $b_i^{\hat k}$ and we let  $|B_i|-1=K$.       The bidding function that would be optimal in the absence of agency is shown in gray, with bidding cutoffs $s_i^{auc,k}$.  The equilibrium bidding function is shown in red, with bidding cutoffs $s_i^{*,k}$.
	For lower signals, we have  $s_i^{*,k}> s_i^{auc,k}$ and hence underbidding, while for larger signals we have $s_i^{*,k}< s_i^{auc,k}$ and hence overbidding.}} \label{bottle}
\end{figure}
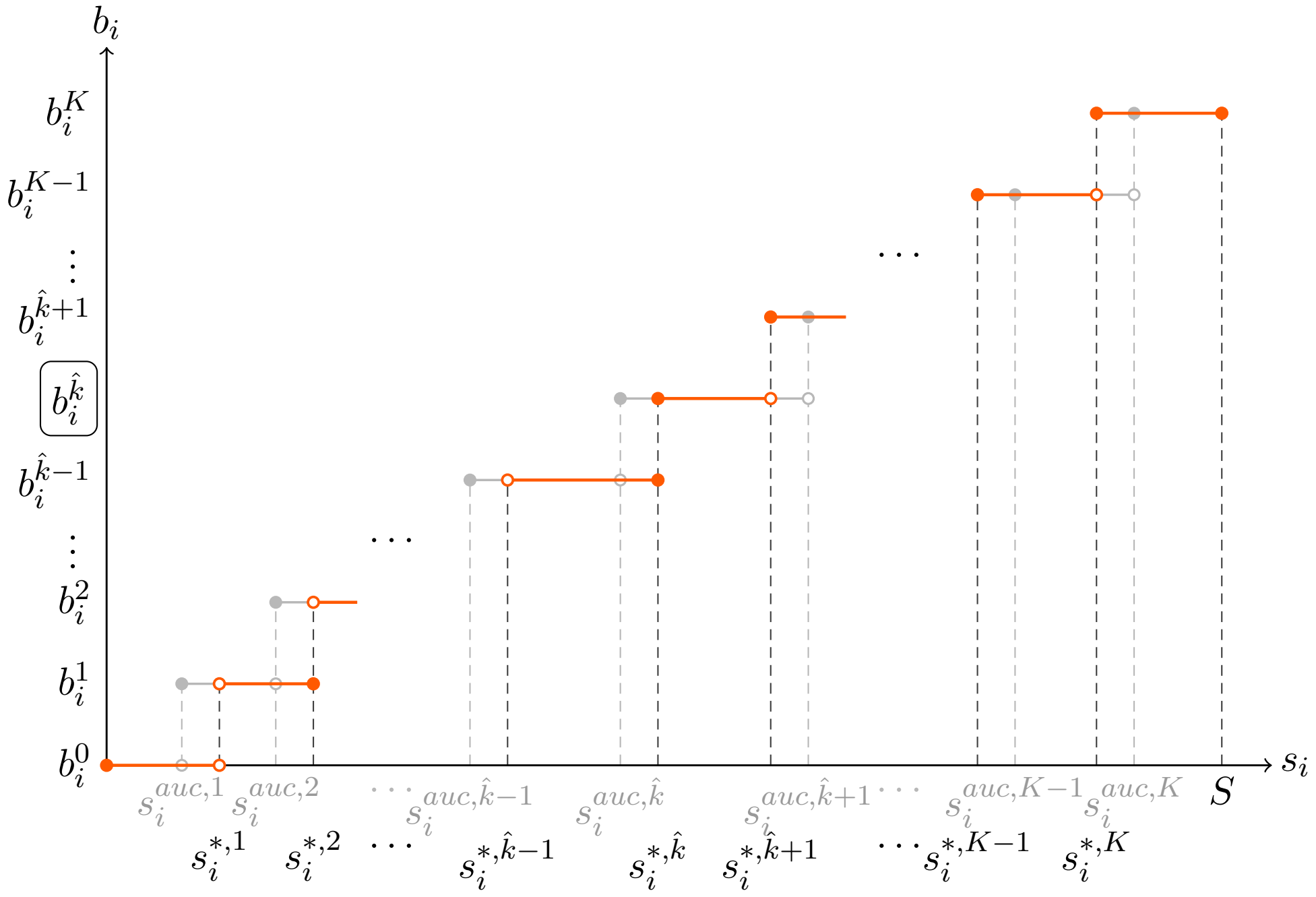

Statement  \eqref{picture2} addresses case in which agent $i$ will appear to be overbidding.
The principal's optimal bid function $\beta_i^*$ switches to bid $b_i^k$  at a signal that is smaller than $s_i^{auc,k}$.    An analyst who neglects the agency relationship will assess this as a case of overbidding.
Principal $i$ optimally induces bid $b_i^{k}$ on the interval $(s_i^{*,k},s_i^{auc,k})$, while a best response to $\beta_{-i}$ in the absence of agents considerations calls for bid $b_i^{k-1}$.   Figure \ref{bottle} illustrates.

Proposition \ref{coda} addresses the case in which the uninformed bidder has more than one optimal bid.  For bids above (or below) the largest (or smallest) uninformed bid, the optimal strategy pushes the cutoffs in the direction of the cutoffs of the uninformed bid.  Between any two uninformed bids, there is a boundary bid with the property that cutoffs below this boundary bid are pushed toward the cutoff of the lower uninformed bid, and cutoffs above this boundary bid are pushed toward those of the upper uninformed bid.

\begin{remark}
Lemma \ref{cookie} provides the foundation for these results.  Other things equal, the principal welcomes variations in the remuneration scheme that make an informed agent more expensive without increasing the payoff of an uniformed agent.  The principal thus has an incentive to raise the payment attached to every bid that is not an optimal bid for an uninformed agent.  As Proposition \ref{coda} describes, this pushes bidding cutoffs toward the cutoffs of uninformed bids.  The complication is that the principal cannot simply increase payments while keeping ``other things equal,'' as shifting bidding cutoffs alters the principal's gross {\em ex ante}  payoff.   The principal increases the payment attached to a bid until either the sacrifice of the principal's gross {\em ex ante} payoff becomes too great, or an uninformed bidder finds the bid in question optimal.

To illustrate this reasoning, consider a maniacal principal whose sole goal is to minimize the agent's rent while preserving the agent's incentive to collect information.
%
%
%
%
Let ${\rm B}_i^{min}(\beta_{-i})\subset \mathcal B_i$ be the (possibly empty) set of bid functions that induces agent $i$ to collect information at minimum cost, given the profile $\beta_{-i}\in \mathcal B_{-i}^+$ of other agents' bid functions.%
\footnote{If every element of $\beta_{-i}$ is constant, for example,   ${\rm B}_i^{min}(\beta_{-i})$ will be empty.}
Appendix \ref{gondola} proves:

\begin{lemma}\label{fish}
If $\rm B_i^{min}(\beta_{-i})$ is nonempty, then it contains a unique bid function $\beta_i^{min}$.  The unique remuneration scheme implementing $\beta_i^{min}$ at minimum cost renders the uniformed agent $i$ indifferent over every bid.
\end{lemma}

\hfill\rule{.1in}{.1in}\bigskip
\end{remark}

\subsection{Underbidding and Overbidding}

The message of Proposition \ref{coda} and Corollary \ref{history} is that delegated bidding can give rise to either underbidding (at relatively low bids) or overbidding (at relatively high bids).  The notions of  low and  high are defined relative to the preferred bid(s) of an uninformed bidder.  In particular, if there is a  
unique optimal uninformed bid $\hat b_i$, then $\hat b_i$ is the dividing line between underbidding and overbidding.  This directs attention to the determination of $\hat b_i$.

Fix a profile of bid functions $\beta$ and consider the bid function $\beta_i=(s_i^1,\ldots, s_i^{|B_i|-1})$.  We say that the responsiveness condition for bid $b_i^k$ holds if
\begin{equation}\label{whale}
	\frac{q(b_i^k,\bbb_{-i})}{q(b_i^{k-1},\bbb_{-i})}< \frac{p(b_i^k,\bbb_{-i}\mid s_i^{k})}{p(b_i^{k-1},\bbb_{-i}\mid s_i^{k})} 
\end{equation}
and the reverse responsiveness condition holds if the reverse strict inequality holds.
The responsiveness condition indicates that increasing one's bid from $b_i^{k-1}$ to $b_i^{k}$ has a greater effect (the right side) on the probability of winning the auction when one has received  signal $s_i^{k}$ (the valuation making an informed bidder  just indifferent between these two bids) than when one has no information (the left side).  The intuition suggesting that we might expect this condition to hold is that observing the valuation $s_i^{k}$ reveals that others have similar valuations, and so will be making similar bids, and hence an increase in bid is likely to have a relatively large effect on the probability of winning.  In contrast, when one has no information, others' valuations and hence bids will be dispersed, and hence an increase in bid has a diluted effect on the winning probability.%
\footnote{Rearrange the responsiveness condition to read
\[
\frac{p(b_i^{k-1},\bbb_{-i}\mid s_i^{k})}	{q(b_i^{k-1},\bbb_{-i})}
	< \frac{p(b_i^k,\bbb_{-i}\mid s_i^{k})}{q(b_i^k,\bbb_{-i})}. 
\]
The formal structure of this condition is then analogous to a monotone likelihood ratio condition from a moral hazard problem, with the numerators giving the probability of various outcomes under high effort (information collection) and the denominators giving the corresponding probabilities under low effort (uninformed bidding).}  

\begin{proposition}\label{gershwin}\hspace{1in}

[\ref{gershwin}.1]	If the responsiveness condition \eqref{whale} holds for all bids $b_i^k$ with $k\ge \hat k+1$,  then the optimal bid for an uninformed bidder $\hat b_i$ is at most $b_i^{\hat k}$.  

[\ref{gershwin}.2] If the reverse responsiveness condition holds for all bids $b_i^k$ with $k\le \hat k$, then 
the optimal bid for an uninformed bidder $\hat b_i$ is at least $b_i^{\hat k}$.  

[\ref{gershwin}.3] If the responsiveness condition \eqref{whale} holds for all bids $b_i^k$ with $k\ge \hat k+1$ and the reverse responsiveness condition holds for all bids $b_i^k$ with $k\le \hat k$, then $b_i^{\hat k}$ is the unique optimal bid for an uninformed bidder.

\end{proposition}

\paragraph{Proof.}
To establish [\ref{gershwin}.1], we need values $k\ge\hat k+1$ to satisfy 
\begin{eqnarray*}
q(b_i^{\hat k},\bbb_{-i})\omega_i(b_i^{\hat k})&>& q(b_i^k,\bbb_{-i})\omega_i(b_i^k) \\
&=& q(b_i^{\hat k},\bbb_{-i})\omega_i(b_i^{\hat k})+\sum_{\ell=\hat k+1}^{k}(q(b_i^{\ell},\bbb_{-i})\omega_i(b_i^{\ell})-q(b_i^{{\ell}-1},\bbb_{-i})\omega_i(b_i^{{\ell}-1})).
\end{eqnarray*}
A sufficient condition for this inequality to hold is that each of the terms $q(b_i^{\ell},\bbb_{-i})\omega_i(b_i^{\ell})-q(b_i^{{\ell}-1},\bbb_{-i})\omega_i(b_i^{{\ell}-1})$ is negative.  For each such term, we have the indifference condition $p(b_i^{\ell},\bbb_{-i}\mid s_i^{{\ell}})\omega_i(b_i^{\ell})-p(b_i^{{\ell}-1},\bbb_{-i}\mid s_i^{\ell})\omega_i(b_i^{{\ell}-1})=0$.  It accordingly suffices for the result that \eqref{whale} holds for all $k\ge \hat k+1$.

An analogous argument establishes [\ref{gershwin}.2] and [\ref{gershwin}.3].
\hfill\rule{.1in}{.1in}\bigskip

\noindent An uninformed bidder in  case [\ref{gershwin}.3] submits bid $b_i^{\hat k}$, while the principal induces underbidding for smaller bids and overbidding for larger bids.  

\begin{example}
We present an example in which \eqref{whale} holds for bids $b_i^k$ with  $k\ge \hat k+1$ and the reverse strict inequality holds for all smaller bids, making $b_i^{\hat k}$ the unique optimal bid for an uninformed bidder.  In the process, we gain some insight into the determination of the bid $b_i^{\hat k}$.    

To keep the notation manageable, we offer an example with two bidders.  Suppose that ties are broken equiprobably and that the bidders have identical  sets of feasible bids, or $B_1=B_2$.  The density $f$ has support on the unit square and is given by
\[
f(s_1,s_2) = 1+\theta (1-\lambda s_1^{\lambda-1})(1-\lambda s_2^{\lambda-1}).
\]
To ensure the density is strictly positive and strictly affiliated, we require $0<\theta <1/(\lambda-1)$ and $\lambda>1$.%
\footnote{To verify strict affiliation, we note the following string of equivalent inequalities, where the first is the definition of strict affiliation (eliminating the initial ``$1$'' terms in the density and using $\theta>0$ to eliminate $\theta$ while preserving the inequality) and $\lambda>1$ suffices for the final inequality.
\begin{eqnarray*}
(1-\lambda \bars_1^{\lambda-1})(1-\lambda \bars_2^{\lambda-1})
+(1-\lambda \rabs_1^{\lambda-1})(1-\lambda \rabs_2^{\lambda-1})
&>&
(1-\lambda \bars_1^{\lambda-1})(1-\lambda \rabs_2^{\lambda-1})
+(1-\lambda \rabs_1^{\lambda-1})(1-\lambda \bars_2^{\lambda-1})\\
 \bars_1^{\lambda-1} \bars_2^{\lambda-1}+ \rabs_1^{\lambda-1} \rabs_2^{\lambda-1}&>& \bars_1^{\lambda-1} \rabs_2^{\lambda-1}+ \rabs_1^{\lambda-1} \bars_2^{\lambda-1}\\
 (\bars_1^{\lambda-1} -\rabs_1^{\lambda-1} )(\bars_2^{\lambda-1} -\rabs_2^{\lambda-1} )&>&0.
\end{eqnarray*}
}

The corresponding cumulative distribution function is
\[
F(s_1,s_2) = s_1s_2+\theta(s_1- s_1^{\lambda})(s_2-s_2^{\lambda})
\]
and the marginal distribution is
\[
F(s_2\mid s_1) = s_2+\theta (1-\lambda s_1^{\lambda-1})(s_2- s_2^{\lambda}).
\]
We have
\begin{eqnarray*}
	\frac{q(b_1^k,\bbb_{2})}{q(b_1^{k-1},\bbb_{2})}
	&=&
	\frac{\frac12[F(1,s_2^{k+1})-F(1,s_2^k)]+F(1,s_2^k)}
	{\frac12[F(1,s_2^k)-F(1,s_2^{k-1})]-F(1,s_2^{k-1})}\\
	&=& 	\frac{F(1,s_2^{k+1})+F(1,s_2^k)}
	{F(1,s_2^k)+F(1,s_2^{k-1})}\\
	\frac{p(b_1^k,\bbb_{-i}\mid s^{k})}{p(b_1^{k-1},\bbb_{-i}\mid s^{k})}
	&=&
	\frac{\frac12[F(s_2^{k+1}\mid s_1^k)-F(s_2^k\mid s_1^k)]+F(s_2^k\mid s_1^k)}
	{\frac12[F(s_2^k\mid s_1^k)-F(s_2^{k-1}\mid s_1^k)]-F(s_2^{k-1}\mid s_1^k)}\\
	&=& 	\frac{F(s_2^{k+1}\mid s_1^k)+F(s_2^k\mid s_1^k)}
	{F(s_2^k\mid s_1^k)+F(s_2^{k-1}\mid s_1^k)}.
	\end{eqnarray*}	
From \eqref{whale}, the responsiveness condition ($<$) and the reverse responsiveness condition ($>$) are then
\begin{equation*}
\frac{q(b_1^k,\bbb_{2})}{q(b_1^{k-1},\bbb_{2})}
=
\frac{F(1,s_2^{k+1})+F(1,s_2^k)}
{F(1,s_2^k)+F(1,s_2^{k-1})}
	\lessgtr
	\frac{F(s_2^{k+1}\mid s_1^k)+F(s_2^k\mid s_1^k)}
	{F(s_2^k\mid s_1^k)+F(s_2^{k-1}\mid s_1^k)}
=
	\frac{p(b_1^k,\bbb_{-i}\mid s^{k})}{p(b_1^{k-1},\bbb_{-i}\mid s^{k})},
	\end{equation*}
or, equivalently, 
\[
\frac{s_2^{k+1}+s_2^k}{s_2^k+s_2^{k-1}}
~\lessgtr~
\frac{s_2^{k+1}+s_2^k+\theta[1-\lambda (s_1^k)^{\lambda-1}][s_2^{k+1}+s_2^k-(s_2^{k+1})^{\lambda}-(s_2^{k})^{\lambda}]}
{s_2^{k}+s_2^{k-1}+\theta[1-\lambda (s_1^k)^{\lambda-1}][s_2^{k}+s_2^{k-1}-(s_2^{k})^{\lambda}-(s_2^{k-1})^{\lambda}]}.
%
%
%
\]
If $1-\lambda (s_1^k)^{\lambda-1}>0$, the {\em reverse responsiveness} condition is equivalent to
\begin{equation}\label{crash}
\frac{s_2^{k+1}+s_2^k}{s_2^k+s_2^{k-1}}
>
\frac{s_2^{k+1}-(s_2^{k+1})^{\lambda}+s_2^{k}-(s_2^{k})^{\lambda}}
{s_2^{k}-(s_2^{k})^{\lambda}+s_2^{k-1}-(s_2^{k-1})^{\lambda}}
\end{equation}
which in turn is equivalent to
\[
\frac{s_2^{k+1}+s_2^k}{s_2^k+s_2^{k-1}}
<
\frac{(s_2^{k+1})^{\lambda}+(s_2^{k})^{\lambda}}
{(s_2^{k})^{\lambda}+(s_2^{k-1})^{\lambda}},
\]
which follows from $\lambda>1$ and $s_2^{k+1}>s_2^k>s_2^{k-1}$.   

%
%
%
%
In contrast, if $1-\lambda (s_1^k)^{\lambda-1}<0$, then the {\em responsiveness} condition is  equivalent to \eqref{crash}, which again holds.  
	%
%
%
%
%
%
%
%

Now let us suppose we have a symmetric equilibrium in which $s_1^k=s_2^k$.  Then there will be  an interval of high bids satisfying $1-\lambda (s_i^k)^{\lambda-1}<0$ on which the responsiveness condition holds, and  an interval of lower bids satisfying $1-\lambda (s_i^k)^{\lambda-1}>0$ on which the reverse responsiveness condition holds.  In general, the boundary between the two regions is determined by the unique $\hat k$ with $1-\lambda (s_i^{\hat k})^{\lambda-1}< 0$ and $1-\lambda (s_i^{\hat k-1})^{\lambda-1}> 0$ (with one inequality necessarily strict).  The optimal uninformed bid $\hat b_i$ is then $b_i^{\hat k-1}$.%
\footnote{If there is a (necessarily unique) $k$ with $1-\lambda (s_i^k)^{\lambda-1}=0$, then $b^k$ and $b^{k-1}$ will both be optimal bids for the uninformed bidder.}
The lower $\lambda$, the larger the upper, overbidding region.   The higher $\lambda$, the higher is the optimal uninformed bid and the smaller is the upper, overbidding region.  Intuitively, a higher $\lambda$ corresponds to stronger affiliation, making the auction more competitive and hence pushing the optimal uninformed bid upward.
Perhaps ironically, more intense competition leads to more underbidding.  \hfill\rule{.1in}{.1in}
\end{example}

\section{Existence of Equilibrium}\label{exist}

\subsection{The Existence Result}

This section establishes the following existence-of-equilibrium result.

\begin{proposition}\label{existence}
For all sufficiently small but strictly positive vectors $(c_1,\ldots, c_I)$, an equilibrium with information collection exists. 	
\end{proposition}	

\noindent  It is no surprise that we need the vector of information costs $(c_1,\ldots, c_I)$ to be sufficiently small.  One can always make information collection so costly as to ensure that no principal finds it worthwhile.  As we proceed, we indicate where we use this assumption.

To establish Proposition  \ref{existence} we first examine a  ``constrained'' game.  Two constraints enter this game.  First, the principals are forced to induce their agents to collect information.   Second, each principal $i$ is restricted to bid functions drawn from 
\[
\mathcal{B}^\varepsilon_i = \{ \beta_i\in \mathcal{B}_i^+\colon
\eee\le f([0,s_i^1)) \le 1-\varepsilon\},
\]
where $\eee$ is taken from (A2) and (A3) in our assumptions.  The definition of equilibrium in the constrained game is thus given by Definition \ref{cracker}, with condition [\ref{cracker}.3] omitted and the maximization defining the correspondence $\Phi^P_i(\bbb_{-i})$ in \eqref{desktop} restricted to the domain $\mathcal{B}^\varepsilon_i $.  
 We show that an equilibrium in the constrained game exists, and then show that for sufficiently small information costs $(c_1,\ldots, c_I)$, the restriction that agents are induced to collect information and the restriction that principals implement bid functions from $\mathcal{B}^\varepsilon_i $ do not bind. The equilibrium identified in the  constrained game is thus an equilibrium in the original game of interest.

\subsection{Equilibrium in the Constrained Game}

The set $\mathcal{B}^\varepsilon_i$  has a convenient structure that allows us to construct a
fixed point argument establishing that the constrained game 
has an equilibrium.

We first note that the set $\mathcal{B}^\varepsilon_i$ has the property that every profile of bid functions $\beta\in \mathcal{B}^\eee = \times_i \mathcal{B}_i^\eee$ satisfies \eqref{wingback}, because
\[
b_i^0=\essinf \beta_i = \essinf \beta_j=b_j^0.
\]
Hence, from Proposition \ref{turkey},  there exists an essentially unique, cheapest remuneration scheme
$\omega_i\in \mathcal{W}_i$ that induces $\beta_i$, denoted by  $\omega_i(\beta_i, \beta_{-i})$.  We can insert $\omega_i(\beta_i, \beta_{-i})$
into $ \Pi^A_i(\omega_i, \beta_i, \beta_{-i})$ (cf. \eqref{noodle}) and abuse notation by
interpreting
$ \Pi^A_i(\omega_i(\beta_i,\beta_{-i}), \beta_i, \beta_{-i})$ as a
function from $\mathcal B_i^\eee\times \mathcal B_{-i}^\eee$ to
$\mathbb R$ identifying the payoff of an agent who is induced to implement bid
function $\beta_i\in \mathcal{B}_i^\eee$ at minimum coast by a principal facing bid functions
$\beta_{-i}\in \mathcal{B}_{-i}^\eee$.
Inserting $ \Pi^A_i(\omega_i(\beta_i,\beta_{-i}), \beta_i, \beta_{-i})$ into 
\eqref{alphonse}-\eqref{gaston}, we can then similarly interpret 
$ \Pi^P_i(\omega_i(\beta_i,\beta_{-i}), \beta_i, \beta_{-i})$ as a
function from $\mathcal B_i^\eee\times \mathcal B_{-i}^\eee$ to
$\mathbb R$ identifying the payoff of a principal inducing bid
function $\beta_i\in \mathcal{B}_i^\eee$ and facing bid functions
$\beta_{-i}\in \mathcal{B}_{-i}^\eee$.  We have defined
$\Pi_i^{auc}(\beta_i,\beta_{-i})$ as a function from
$\mathcal B_i^\eee\times \mathcal B_{-i}^\eee$ identifying the principal's
gross {\em ex ante} payoff from the auction. Therefore, we can write principal~$i$'s
payoff as
\[
\Pi_i^P(\omega_i(\beta_i,\beta_{-i}), \beta_i, \beta_{-i}) =
\Pi_i^{auc}(\beta_i,\beta_{-i}) -  \Pi^A_i(\omega_i(\beta_i,\beta_{-i}), \beta_i, \beta_{-i}).
\]

For every~$i$, we can then define the mapping
$\Phi_i^P\colon \mathcal{B}_{-i}^\eee \too \mathcal{B}_i^\eee$ by
\begin{equation}\label{mountain}
	\Phi^P_i(\beta_{-i}) = \arg\max_{\beta_i\in
		\mathcal{B}_{i}^\eee} \Pi^P_i(\omega_i(\beta_i,
	\beta_{-i}), \beta_i, \beta_{-i})\,,
\end{equation}
and the mapping $\Phi^P\colon \mathcal{B}^\eee\too \mathcal{B}^\eee$ by
\[
\Phi^P(\beta) = \times_{i\in I} \Phi^P_i(\beta)\,.
\]

We begin with a key property of the set $\mathcal{B}_i^\eee$.

\begin{lemma}\label{hockey}
	Each $\mathcal{B}^\eee_i $ is a closed subset of $\mathcal{B}_i^+$,
	and hence compact. Furthermore, each $\mathcal{B}_i^\eee$ is an
	absolute retract.
\end{lemma}

\paragraph{Proof.}
As explained in Remark \ref{cabinet}, there is a continuous bijection between the set of
increasing bid functions $\mathcal{B}_i^+$ and a subset of
$\mathbb R^{|B_i|-1}$: the mapping that identifies the bidding function
$\beta_i$ with the vector $s_i=(s_i^1,\ldots, s_i^{|B_i|-1})$, with
$[s_i^k,s_i^{k+1})$ being the interval of signals on which agent~$i$
submits bid $b_i^k$. We can thus view a bidding function $\beta_i$ as
an element of the compact set
\[
R = \{(s_i^1,\ldots, s_i^{|B_i|-1})\in [0,S]^{|B_i|-1}\colon s_i^{k-1}\le
s_i^k,\; k=2,\ldots, {|B_i|-1}\}.
\]
Therefore, the set $\mathcal{B}_i^\eee$ is homeomorphic to the set
\[
R^\eee = \{ s\in R\colon \eee\leq f[0,s_i^1)\leq 1 - \eee\}.
\]
Since $R^\eee$ is a compact and convex subset of the locally convex
topological space $\R^{|B_i|-1}$, it is a compact absolute rectract (Dugundji
\cite[Corollary~4.2]{Dugundji1951}). Therefore $\mathcal{B}_i^\eee$ is
also a compact absolute retract.  \hfill\rule{.1in}{.1in}\bigskip

The next lemma shows that principal~$i$'s
	correspondence $\Phi^P_i\colon \mathcal{B}^\eee_{-i}\too
	\mathcal{B}^\eee_i$ of best responses (cf. \eqref{mountain}) is
	well-behaved.

\begin{lemma}\label{rugby}
	The mapping $\Phi^P_i\colon \mathcal{B}^\eee_{-i}\too
	\mathcal{B}^\eee_i$ is nonempty and closed.
\end{lemma}

\paragraph{Proof.}
Each $\mathcal{B}_i^\eee$ is a compact subset of $\mathcal{B}_i^+$
(Lemma \ref{hockey}), the function
$\Pi^P_i(\omega_i,\beta_i,\beta_{-i})$ is continuous
(Lemma~\ref{porpoise}), and $\omega_i(\beta_i,\beta_{-i})$ is
continuous at every
$\beta\in \mathcal{B}^\eee$.%
\footnote{\label{music}Note that
	$\omega_i$ is continuous only over $\mathcal{B}^\eee$ for
	$\eee > 0$. It is not continuous on the larger set $\mathcal{B}^+$.} 
It follows
from Theorems~17.11 and 17.31 in Aliprantis and Border
\cite{AandB2006} that $\Phi^P_i(\beta)$ is nonempty and closed.
\hfill\rule{.1in}{.1in}\bigskip

We now show that the principals' best responses in the constrained game
 are unique, i.e., that $\Phi^P_i$ is single-valued, for sufficiently small costs.  We
begin with a preliminary result, showing that the principal’s gross
{\em ex ante} payoff is a concave function of the bid function the principal
induces.

\begin{lemma}\label{constable}
Principal $i$’s gross {\em ex ante} payoff $\Pi_i^{auc}(\beta_i,\beta_{-i})$ is a strictly concave function of
	$(r_i^1,\ldots, r_i^{|B_i|-1})$, where $r_i^k = f[0, s_i^k) =
	F(s_i^k)$.
\end{lemma}

\paragraph{Proof.}
Principal $i$’s gross
{\em ex ante} payoff $\Pi_i^{auc}(\beta_i,\beta_{-i})$
can be written as
\begin{align*}
	\Pi_i^{auc}(\beta_i,\beta_{-i}) = & \int_{0}^{s_i^1}\pi_i(b_i^0,\beta_{-i}\mid
	s_i)f(s_i)\,ds_i +\int_{s_i^1}^{s_i^2}\pi^i(b_i^1,\beta_{-i}\mid
	s_i)f(s_i)\,ds_i \\
	&~~~~ + \cdots + \int_{s_i^{|B_i|-1}}^S\pi_i(b_i^{|B_i|-1},\beta_{-i}\mid
	s_i)f(s_i)\,ds_i \\
	= & \int_{0}^{r_i^1}\pi_i(b_i^0,\beta_{-i}\mid F^{-1}(r_i))\,dr_i
	+\int_{r_i^1}^{r_i^2}\pi^i(b_i^1,\beta_{-i}\mid F^{-1}(r_i))\,dr_i \\
	& ~~~~+ \cdots + \int_{r_i^{|B_i|-1}}^1\pi_i(b_i^{|B_i|-1},\beta_{-i}\mid
	F^{-1}(r_i))\,dr_i. \\
\end{align*}
Taking the first derivative with respect to $r_i^k$ yields
\[
\frac{\partial \Pi_i^{auc}}{\partial r_i^k} =
\pi_i(b_i^{k-1},\beta_{-i}\mid F_i^{-1}(r_i^k)) -
\pi_i(b_i^k,\beta_{-i}\mid F_i^{-1}(r_i^k)).
\]
Since $F_i^{-1}(r_i^k)$ is strictly increasing and $\pi_i$ satisfies
strict single crossing \eqref{liszt}, it follows that the expression
above is strictly decreasing in $r_i^k$ for $\mu$-almost all $r_i^k$. Therefore, for the second
derivatives, we have for $k\neq j$,
\[
\frac{\partial^2 \Pi_i^{auc}}{\partial r_i^k\,\partial r_i^j}=0,
\]
and, on the diagonal, for $\mu$-almost all $r_i^k$,
\[
\frac{\partial^2 \Pi_i^{auc}}{\partial (r_i^k)^2}<0.
\]
The Hessian of $\Pi_i^{auc}$ as a function of
$(r_i^1, \ldots, r_i^{|B_i|-1})$ is therefore a diagonal matrix with strictly
negative entries for $\mu$-almost all $r_i^k$:
\[
H=
\begin{pmatrix}
	\frac{\partial^2 \pi_i}{\partial (r_i^1)^2} & 0 & \cdots & 0\\
	0 & \frac{\partial^2 \pi_i}{\partial (r_i^2)^2} & \cdots & 0\\
	\vdots & \vdots & \ddots & \vdots\\
	0 & 0 & \cdots & \frac{\partial^2 \pi_i}{\partial (r_i^{|B_i|-1})^2}
\end{pmatrix}.
\]	
\hfill\rule{.1in}{.1in}

\bigskip	

We now bring payments to the agent into the picture:

\begin{lemma}\label{singleton}
	For all sufficiently small but strictly positive cost vectors
	$(c_1,\ldots, c_I)$, the mapping
	$\Phi^P_i\colon \mathcal{B}_{-i}^\eee\too \mathcal{B}_i^\eee$ is
	single-valued.
\end{lemma}

\paragraph{Proof.}
The Hessian of $\Pi_i^{auc}$ is independent of the vector $(c_1,\ldots, c_I)$ and is  negative definite $\mu$-almost everywhere on a compact set (from Lemma \ref{constable}).  The entries of the Hessian are continuous functions of $(r_i^1,\dots, r_i^{|B_i|-1})$, and hence the values of the principal minors of this Hessian are uniformly bounded away from zero on their domains.  Given any $\beta\in \mathcal{B}^\eee$, the function $\Pi^A_i$ is given by the expression
\begin{equation}\label{matt}
\Pi^A_i(\omega_i({\beta}_i, \beta_{-i}), \beta_i, \beta_{-i}) =
c_i \left[1 + \frac{q(b^{\hat{k}}_i, \beta_{-i})}{\sum_{k=1}^{|B_i|} \int_{r_i^{k-1}}^{r_i^k} P^k p(b_i^k,
	\beta_{-i}\mid F^{-1}(r_i)) \,dr_i - q(b^{\hat{k}}_i, \beta_{-i})} \right]\,,
\end{equation}
where
\[
P^k =
\begin{cases}
	\prod_{j=k}^{\hat{k}-1} \frac{p(b_i^{j+1}, \beta_{-i}\mid
		F^{-1}(r_i^{j+1}))}{p(b_i^j, \beta_{-i}\mid F^{-1}(r_i^{j+1}))}
	& \text{if } k<\hat{k}, \\
	1 & \text{if } k=\hat{k}, \\
	\prod_{j=\hat{k}+1}^k \frac{p(b_i^{j-1}, \beta_{-i}\mid F^{-1}(r_i^j))}{p(b_i^j,
		\beta_{-i}\mid F^{-1}(r_i^j))} & \text{if } k>\hat{k},
\end{cases}
\]
and $\hat b_i = b_i^{\hat{k}}$ is one of the preferred bids by the uninformed agent.%
\footnote{We use the convention that $r_i^0=0$ and 	$r_i^{|B_i|}=1$.} 
As the vector $(c_1,\ldots, c_I)$ converges to zero, so does $\Pi^A_i(\omega_i({\beta}_i, \beta_{-i}), \beta_i, \beta_{-i})$ and its Hessian.  Furthermore, each entry of the Hessian of $\Pi_i^A$ is uniformly continuous on $(r_i^1, \ldots, r_i^{|B_i|-1})$.  Hence, for each~$i$, there exists a sufficiently small, nonzero $c_i$ such that the function $\Pi_i^P(\omega_i(\beta_i, \beta_{-i}), \beta_i, \beta_{-i}) = \Pi_i^{auc}(\beta_i, \beta_{-i}) - \Pi^A_i(\omega_i({\beta}_i, \beta_{-i}), \beta_i, \beta_{-i})$ has a Hessian that is negative definite $\mu$-almost everywhere for every $\beta\in \mathcal{B}^\eee$. Principal~$i$'s payoff $\Pi^P_i$ is thus strictly concave in $(r_i^1,\ldots, r_i^{|B_i|-1})$, and so has a unique maximizer.
\hfill\rule{.1in}{.1in}\bigskip


\noindent This is the first of two places where we invoke the assumption that
the costs of information collection are sufficiently small. 

\begin{corollary}\label{hammer}
	The mapping $\Phi^P_i\colon \mathcal{B}_{-i}^\eee\too
	\mathcal{B}_i^\eee$ is continuous for every sufficiently small $(c_1,
	\ldots, c_{I})$.
\end{corollary}

We now collect these pieces to establish the existence of an
equilibrium in the constrained game.  In particular, the next lemma
establishes that the mapping $\Phi^P\colon \mathcal{B}^\eee\to
\mathcal{B}^\eee$ has a fixed point $\beta^*$.

\begin{lemma}\label{cheese}
	The mapping $\Phi^P\colon \mathcal{B}^\eee\to
	\mathcal{B}^\eee$ has a fixed point, that is, there exists
	$\beta^*\in \mathcal{B}^\eee$ such that $\Phi^P(\beta^*) = \beta^*$.
\end{lemma}

\paragraph{Proof.}
Each $\mathcal B_i^{\eee}$ (Lemma \ref{hockey}) and hence
$\mathcal B^{\eee}$ are compact Hausdorff absolute retracts.  The functions
$\Phi^P_i$ (Corollary \ref{hammer}) and hence $\Phi^P$ are continuous.
The result then follows from the fact that compact absolute retracts
have the fixed point property and that $\Phi^P$ is a continuous
function.  \hfill\rule{.1in}{.1in}\bigskip

\subsection{Relaxing the Constraints}

We now show that the equilibrium of the constrained game we have found is also an equilibrium of the game with no such constraints, for all sufficiently small vectors $(c_1,\ldots, c_I)$ of information-gathering costs.   This is the second place in which we appeal to sufficiently small costs of collecting information.

Let  $(c_1^n,\ldots, c_I^n)_{n}$ be a sequence of vectors in $\mathbb R^I_{++}$ converging to $(0,\ldots, 0)$.      For each $n$, let $(\www^n,\beta^n)$ be a profile of remuneration schemes and bid functions that constitute an equilibrium of the constrained game.  Because each $\beta^n$ is an element of the compact set $\mathcal B^{\eee}$, there exists a subsequence, for simplicity denoted by  $(\beta^n)_n$, that  converges to a limit $\beta^{\dagger}$.  Because the function $\www$ is continuous on $\mathcal B^{\eee}$, the corresponding sequence $(\www^n)_n$ converges to the  limit $\www^{\dagger}=\omega_i(\beta_i^{\dagger},\beta_{-i}^{\dagger})$. 

We first show that the limiting profile of bid functions $\beta^{\dagger}$ is an equilibrium of an auction in which there are no agents, principals are informed,  and principals bid on their own behalf, but each principal $i$ is  constrained to bid functions in the set $\mathcal B_i^{\eee}$.

\begin{lemma}\label{ballpoint}
	If $\beta^{\dagger}$ is the limiting profile of bid functions, then
	for every~$i\in I$ and every $\beta_i\in \mathcal{B}_i^{\eee}$,
	\[
	\Pi_i^{auc}(\beta_i^{\dagger}, \beta_{-i}^{\dagger}) \geq
	\Pi_i^{auc}(\beta_i, \beta_{-i}^{\dagger})\,.
	\]
\end{lemma} 

\paragraph{Proof.}
Let $(\beta^n)_n$ be a sequence of equilibrium bid function profiles in
$\mathcal{B}^{\eee}$, and suppose $(\beta^n)_n$ converges to
$\beta^{\dagger}\in \mathcal{B}_i^{\eee}$. Since these are equilibrium
profiles in the constrained game, it follows that for every $n$
\[
\Pi_i^{auc}(\beta_i^n, \beta_{-i}^n) - 
\Pi_i^A(\omega_i(\beta_i^n, \beta_{-i}^n), \beta_i^n, \beta_{-i}^n) 
\geq 
\Pi_i^{auc}(\beta_i,\beta_{-i}^n) -
 \Pi_i^A(\omega_i(\beta_i, \beta_{-i}^n), \beta_i,
\beta_{-i}^n)\,,
\]
for every~$i$ and every $\beta_i\in \mathcal{B}_i^{\eee}$.

Continuity of $\Pi_i^{auc}$ on $\mathcal{B}^{\eee}$
(Lemma~\ref{porpoise}) implies that
$\Pi_i^{auc}(\beta_i^n, \beta_{-i}^n)$ and
$\Pi_i^{auc}(\beta_i, \beta_{-i}^n)$ converge to
$\Pi_i^{auc}(\beta_i^{\dagger}, \beta_{-i}^{\dagger})$ and
$\Pi_i^{auc}(\beta_i, \beta_{-i}^{\dagger})$ respectively. Further,
continuity of $\Pi_i^A$ on $\mathcal{B}^{\eee}$
(Lemma~\ref{porpoise}), combined with continuity of $\omega_i$ on the
same domain and the fact that $\omega_i$ converges to zero as $c^n$
converges to zero, implies that
$\Pi_i^A(\omega_i(\beta_i^n, \beta_{-i}^n), \beta_i^n, \beta_{-i}^n)$
and $\Pi_i^A(\omega_i(\beta_i, \beta_{-i}^n), \beta_i, \beta_{-i}^n)$
converge to zero. Therefore, in the limit, we have
\[
\Pi_i^{auc}(\beta_i^{\dagger}, \beta_{-i}^{\dagger}) \geq
\Pi_i^{auc}(\beta_i, \beta_{-i}^{\dagger})\,,
\]
for every~$i$ and every $\beta_i\in \mathcal{B}_i^{\eee}$.
\hfill\rule{.1in}{.1in}

\bigskip

Building on this result, we show that the limiting bid profile $\beta^{\dagger}$ is contained in $\mathcal B^{2\eee}$.  The argument establishing this containment implies that $\beta^{\dagger}$ is an equilibrium of an auction in which there are no agents, principals are informed and bid on their own behalf, and each principal $i$ is allowed to choose bid functions from the set $\mathcal B_i$ rather than $\mathcal B_i^{\eee}$.

\begin{lemma}\label{muffin}
The limiting profile of bid functions $\beta^{\dagger}$ is contained in $\mathcal B^{2\eee}$ and is an equilibrium of the auction in which there are no agents and each principal $i$ observes the signal $s_i$ and 
chooses a bid function  on her own behalf from the set $\mathcal B_i$.
\end{lemma}

\paragraph{Proof.}
From Lemma \ref{ballpoint}, the bid function $\beta_i^{\dagger}$ maximizes $\Pi_i^{auc}(\beta_i,\beta_{-i}^{\dagger})$ over the set $\mathcal B_i^{\eee}$.   We use Assumptions [A.1], [A.2] and [A.3] to show that any such maximizer must be contained in $\mathcal B_i^{2\eee}$.   This immediately gives $\beta^{\dagger}\in \mathcal B^{2\eee}$, and also implies that $\beta^{\dagger}$ is an equilibrium of 
an auction in which there are no agents, principals are informed and bid on their own behalf, and each principal $i$ is allowed to choose bid functions from the set $\mathcal B_i$.

First, Assumptions [A.1] and [A.2] stipulate that, with probability at least $2\eee$, a sufficiently low signal $\tilde s_i$ arrives ensuring that bidder $i$ would prefer bid $b_i^0$, whether winning or losing, to winning the auction with positive probability at any higher bid.  Because $\beta_{-i}^{\dagger}\in \mathcal B^{\eee}$ and $f$ has full support, for every signal $s_i$, every bid higher than $b_i^0$ wins the auction with positive probability.  Hence, $\beta_i^{\dagger}$ satisfies   $2\eee\le f[0,s_i^1)$.  
%
%
%
%

Next,  from Assumption [A.3], with probability at least $2\eee$, a sufficiently high signal $\tilde s_i$ arrives ensuring that bidder $i$ would  prefer placing bid $b_i^1$ or a higher bid rather than $b_i^0$, as long as bid $b_i^1$ wins the auction with positive probability.   Again, because $\beta_{-i}^{\dagger}\in \mathcal B^{\eee}$ and $f$ has full support, for every signal $s_i$, every bid higher than $b_i^0$ wins the auction with positive probability.  Hence, $\beta_i^{\dagger}$ satisfies $f[0,s_i^1)\le 1-2\eee$.
\hfill\rule{.1in}{.1in}

\bigskip

We next show that for all sufficiently large $n$, every principal prefers to induce her agent to collect information rather than submit an uninformed bid.

\begin{corollary}
For all sufficiently large $n$ (and hence sufficiently small costs), the equilibrium $(\www^n,\beta^n)$ of the constrained game satisfies condition [\ref{cracker}.3] in Definition \ref{cracker}, that is, each principal prefers to induce her agent to collect information rather than submit an uninformed bid.  
\end{corollary}	

\paragraph{Proof.}
Suppose to the contrary that there is a subsequence of equilibria, denoted by $(\www^n,\beta^n)_n$, every element of which fails condition [\ref{cracker}.3].   We establish a contradiction.  

For every $n$  there exists a principal $i$ and a bid $b_i^n$ such that principal $i$ fares better with the constant bid function that places bid $b_i^n$ than in the constrained equilibrium with information collection, which is to say that
\[
\Pi^P_i(\omega_i^n,  \beta_i^n, \beta_{-i}^n)~<~\int_0^S\pi_i(b_i^n,\beta_{-i}^n\mid s_i)f(s_i)ds_i.
\]
By again taking a subsequence if necessary, and noting that $\Pi^A(\www^n,\beta_i^n,\beta_{-i}^n)$ converges to zero,  there must then exist a limiting bid $b_i$ such that%
%
%
%
%
\[
 \int_0^S\pi_i(\beta_i^{\dagger},\beta_{-i}^{\dagger}\mid s_i)f(s_i)ds_i~=~ \Pi_i^P(\omega_i^{\dagger},\beta_i^{\dagger},\beta_{-i}^{\dagger})~\le~\int_0^S\pi_i(b_i,\beta_{-i}^{\dagger}\mid s_i)f(s_i)ds_i.
\]
This implies that it is a best response for principal $i$, in the auction with costless information and no agency, to submit the constant bid function that attaches bid $b_i$ to every signal $s_i$, in contradiction to Lemma \ref{muffin}.  
\hfill\rule{.1in}{.1in}

\bigskip

To complete the proof, we show that for sufficiently large $n$, the constraint that each principal $i$ draw her bid function from the set $\mathcal B_i^{\eee}$ does not bind.  

\begin{lemma}\label{chapel}
For all sufficiently large $n$, $\beta_i^n$ is contained in the interior of 	$\mathcal B_i^{\eee}$.
\end{lemma}

\paragraph{Proof.}
Lemma  established that  $\beta^{\dagger}\in \mathcal B^{2\eee}$.  Because $(\beta^n)_n$ converges to $\beta^{\dagger}$ and the sets $\mathcal B_i^{2\eee}\subsetneq \mathcal B_i^{\eee}$ are both closed, this ensures that for sufficiently large $n$,  $\beta^n$ is contained in the interior of $\mathcal B^{\eee}$.
\hfill\rule{.1in}{.1in}
\bigskip

We have not commented on the uniqueness of equilibrium.  If the underlying auction devoid of agency has a unique equilibrium, then we believe that there will be a unique equilibrium in the game played by our principals.  If there are multiple equilibria in the underlying auction, then there will likely be multiple equilibria in our game as well, with one equilibrium corresponding to each of the equilibria in the game without agency.  

\section{Relationship To The Literature}\label{pasta}

We connect to the literature at five points.  

\subsection{Multiple Principals and Agents}

Our auction involves multiple principals and multiple agents, with information interdependence among the agents.     In one corner of the related literature are models in which a single principal faces a collection of agents.  The typical result here is an impossibility theorem showing that when agents' valuations are interdependent, the principal can implement efficient outcomes only in rather special cases.  Jehiel and Moldovanu \cite{, JandM05,JandM2001} present an impossibility result for Bayes-Nash implementation, while Jehiel, Meyer-ter-Veyn, Moldovanu and Zame \cite{JMMZ2006} present an even stronger impossibility for {\em ex post} implementation.  Maskin \cite{Maskin2003} presents a useful survey.  

The more challenging difficulties in our case arise out of the presence of multiple principals.  The study of interactions between multiple principals has its origins in the common agency paper of Bernheim and Whinston \cite{BandW1986}, in which a single agent responds to mechanisms offered by each of a collection of principals. 
When multiple principals offer mechanisms to agents,  each principal can offer a contract that ``undoes'' the contracts of the others, and a principal's ability to condition an agent's contract  on the contracts offered by other principals risks an infinite regress, bringing the very notion of a mechanism into question.   Epstein and Peters \cite{EandP1999} respond by formulating a revelation principle for competing mechanisms, with Peters \cite{peters2014} offering a helpful exposition.  The flexibility allowed by such mechanisms has been exploited to produce folk theorems showing that appropriately designed mechanisms can give rise to virtually any outcome.  See Attar, Campioni, Mariotti and Piaser \cite{ACMP2021}, Fershtman, Judd and Kalai \cite{FJK1991}, Peters and Troncoso-Valverde \cite{PandTV2013}, Szentes \cite{Szentes2015}, and Yamashita \cite{Yamashita2010}
for examples.   

 In contrast to the common agency literature and the multiple-agents literature of the preceding paragraph, each principal in our setting employs a distinct agent.  Moreover,  our goal is to model the effects of agency in the presence of commonly-observed and commonly-studied remuneration schemes and auction formats.    We accordingly assume that the principal can make payments to the agent in the form of a fixed fee supplemented by bonuses in the event the agent wins the auction, with the latter depending  on the bid with which the agent wins.   We view the bonuses as either representing literal payments to the agent or as capturing the reputation or career concerns benefits of being able to point to a victory at a favorable bid.  

\subsection{Delegation}

The principals in our setting must delegate the task of bidding to agents.  We interpret this delegation as reflecting technological constraints.  The principals, whether sole owners of privately-held firms or shareholders of publicly held firms, do not have the time or expertise to collect information and do their own bidding. 

A large literature studies delegation in a hidden-information (rather than hidden action) setting in which transfers are {\em not} available (Alonso and Matouschek \cite{AandM2008}, Dessein \cite{dessein2002}, H\"{o}lmstrom \cite{Bengt1984}, Melumad and Shibano \cite{MandS1991}, Mylovanov \cite{mylovanov2008}).   The message of the literature is that in the absence of transfers, the optimal mechanism can often be characterized by a restricted ``delegation set'' of actions, with the agent given free reign to choose within this set.  In contrast, our principals place no restrictions on the actions the agents can take, while relying on transfers to create incentives.

\subsection{Equilibrium in Bayesian Games}

We examine pure equilibria. Reny and Zamir \cite{RandZ2004} note that disconcertingly strong assumptions are required to ensure conventional single crossing conditions.  Reny and Zamir show that a less demanding single crossing condition, applying only to individually rational auction bids that do not tie with the winning bid, suffices to ensure the existence of a pure equilibrium in a first-price auction.

 Building on a large literature on auctions and games with complementarities, Athey \cite{athey2001} and McAdams \cite{Mcadams2003} exploit single crossing conditions to establish the existence of pure strategy equilibria and monotone pure strategy equilibria in games of incomplete information.  
  Reny \cite{Reny2011} provides an alternative extension of Athey's \cite{athey2001} result, exploiting the fact that one can often show that the sets of pure strategy best responses in games of incomplete information are contractible.  This allows the application of the  Eilenberg-Montgomery fixed point theorem.  

We similarly rely on an application of the Eilenberg-Montgomery fixed point theorem.  A key step in the argument  is to show that a principal always has a unique best response to the actions of the other principals.  This in turn allows us to show that the principals' best-response mapping is continuous, opening the door to the application of the fixed-point theorem.

\subsection{Bidding Distortions}\label{bubble}


A tendency to overbid is frequently linked to auctions with affiliated values, where winning the auction conveys adverse information about others' signals and hence the value of the object.  Attention was first drawn to overbidding by Capen, Clapp and Campbell's \cite{CCC1971} analysis of oil-drilling-rights auctions, introducing the phrase ``winner's curse'' in the process.  Hendricks, Porter and Boudreau \cite{HPB1987} (see also Hendricks and Porter \cite{HandP1988}) provided additional evidence from drilling rights auctions.  For surveys of the many subsequent studies, see McAfee and McMillan \cite[Section XII]{MandM87}, Thaler \cite{Thaler1988wc,Thaler92}, Wilson \cite[Section 9.2]{Wilson92}, and Laffont \cite[Section 3]{Laffont1997}.  

A large experimental literature has similarly studied bidding distortions.  Early studies focusing on overbidding include Bazerman and Samuelson \cite{BandS1983}, Kagel, Harstad and Levin \cite{KHL87}, Kagel and Levin \cite{KandL1986}, Kagel, Levin and Harstad \cite{KLH1995} and Lind and Plott \cite{LandP1991}.  For surveys, see Davis and Holt \cite[Chapter 5]{DandH93}, Kagel \cite[Section 2]{Kagel95}, and Kagel and Levin \cite{KandL02}.  In contrast, Cox, Smith and Walker \cite{CSW1988}, Ivanova-Stenzel and Sonsino \cite{ISandS2004}, and Kirchkamp and Rei{\ss} \cite{KandR2019} provide experimental evidence of underbidding, particularly at low bids.  Tan and Liu \cite{TandL2022} provide a useful introduction to the literature.  

There are typically no principals and agents in auction experiments, so the presence of underbidding and overbidding in that setting must reflect other considerations.  We accordingly view agency considerations as one factor, perhaps among many, pushing bidders away from seemingly optimal bids.

Explanations of  bidding distortions typically appeal to some relaxation of the assumption that bidders are flawless Bayesian expected utility maximizers with correct beliefs.  Kagel and Levin \cite{KandL1986} attribute the overbidding of their experimental subjects to  the failure to condition on the information revealed by winning the auction.  Similar reasoning appears in Eyster and Rabin's \cite{EysterandRabin2005} cursed equilibrium concept.  Crawford and Iriberri \cite{CandI2007} show that level-$k$ thinking can lead to overbidding, while Goeree, Holt and Palfrey \cite{GHP02} show that quantal response equilibria can exhibit overbidding.  Cox, Smith and Walker \cite{CSW1992}  and Holt and Sherman \cite{HandS1994} suggest that overbidding may reflect preferences that place value on winning the auction, in addition to expected payoffs.  These explanations lead  either to overbidding throughout the entire range of bids, or underbidding throughout the range.  In contrast, we find that the optimal remuneration scheme induces the agent to underbid when submitting low bids and overbid when submitting high bids.

Bichler and Paulsen \cite{BandP2018} show that overbidding can occur in a multiunit auction in which principals hire agents to bid on their behalf.  The principals in their model maximize expected payoffs, while the agents prefer to maximize the value of their purchases.  Engelbrecht-Wiggans \cite{EWiggans1987} similarly stresses the importance of agency problems on the part of bidders who have preferences for larger purchases,  while Bichler and Goeree \cite{BandG2017} and Schmidt \cite{Schmidt2005} highlight the importance of agency problems in spectrum auctions.   

In contrast, our agents have no intrinsic preferences over the outcome of the auction, and the principal must create bidding incentives by tailoring the agent's payment to the auction outcomes.  
The remuneration schemes must induce the bidding agents to exert appropriate effort and submit appropriate bids, and it is the interaction between these two desiderata that gives rise to bidding distortions.

\subsection{Selling Firms to Agents}

The agents in our model, though not necessarily the principals, are risk neutral.  It is a familiar result in the literature that a principal facing a single, risk-neutral agent can solve the agency problem by making the agent the residual claimant for the project, i.e., ``selling the project to the agent''  (Dutta and Radner \cite[p. 874]{DandR1994}).  We preclude this possibility by assuming that the agents in our model have limited liability,  and hence cannot make payments to the principal, whether {\em ex ante} or {\em ex post}.  

\section{Discussion}\label{out}

We believe that our model will find applications beyond delegated bidding in auctions.  There are many other circumstances in which principals interact through agents---indeed, most business-to-business interactions take this form, as do many interactions in financial markets.  In each case, the basic intuition should hold, namely that marginal adjustments away from the strategy the principal would adopt in the absence of an agency relationship impose only second-order losses on the principal, while raising the prospect of first-order gains in reducing the agent's rent.  This suggests that  anomalous behavior in many other settings may reflect optimal contracting between a principal and her agent.

In our auction application, we add another entry to the list of possible explanations of why we may observe bidding distortions.  As noted, some auctions exhibit bidding anomalies without agency relationships, such as auctions in laboratory experiments, and so we cannot hope that agency explains {\em every} aspect of bidding distortion.  However, it would be surprising if principals delegating bidding to agents did not recognize that they need to create appropriate incentives, and that minimizing the cost of these incentives may involve adjustments in the prescribed bidding behavior.  Moreover, the result is not simply an argument for why we should see either overbidding or underbidding, but rather an indication that we should see underbidding at low bids and overbidding at high bids. 

One may be concerned that we have discovered a tail wagging the dog, in the sense that the cost of remunerating agents often pales in comparison to the stakes of the auction, suggesting that squeezing the relatively insignificant rents of the agent is unlikely to generate large distortions in the auction.  However, beginning with the arguments of Harrison \cite{Harrison1989}, there is reason to believe that the payoff surfaces of an auction can be surprisingly flat.  As a result, relatively small savings in agents' rents may be purchased at the affordable price of large deviations in bidding behavior. Cramton \cite[Section 7]{Cramton2002} argues that agency problems can lead to significant bid distortions in spectrum auctions.  Similarly, de Bodt, Cousin and Roll \cite[p. 1568]{DBCandR2018} argue that agency problems can give rise to significant overbidding in merger and acquisition contests.   It may be prohibitively expensive to induce a financial intermediary to implement the principal's preferred strategy, rather than taking excessive risk, allowing hedge fund managers to become billionaires.  The principal may then accept significant adjustments in the implemented strategy in order to reduce the intermediary's rent.

At a higher level, the zeitgeist of the principal-agent literature is that actions are distorted to reduce rents.  
Examples in other settings in which principals distort outcomes in order to reduce the rents of information-collecting agents include Chade and Kovrijnykh \cite{CandK2016}, Demski and Sappington \cite{DandS1987}, Lambert \cite{Lambert1986} and Szalay \cite{Szalay2005}.

\appendix 

\section{Appendix}

\subsection{Definition of Affiliation}\label{gumtree}

Let  $f\colon \R^I\to \R$ denote a probability
density function.
We say that $f$ is affiliated whenever
\[
f(\tilde{x}\vee \hat{x}) f(\tilde{x}\wedge \hat{x}) \geq f(\tilde{x})
f(\hat{x})\,,
\]
for every $\tilde{x},\hat{x}\in \mathbb R^I$. We say that $f$ is strictly
affiliated whenever
\[
f(\tilde{x}\vee \hat{x}) f(\tilde{x}\wedge \hat{x}) > f(\tilde{x})
f(\hat{x})\,,
\]
for every $\tilde{x}$ and $\hat{x}$ such that $\tilde{x}$, $\hat{x}$,
$\tilde{x}\vee \hat{x}$, and $\tilde{x}\wedge \hat{x}$ are in the
support of $f$ and
$\hat{x}\wedge \tilde{x} < \hat{x}, \tilde{x} < \hat{x}\vee
\tilde{x}$.%
\footnote{$x<y$ if $x_i\le y_i$ for $i=1,\ldots I$ and $x \neq y$.}

\subsection{Details, Proof of Lemma \ref{lem:p_v}}\label{table}

The first two lemmas in this appendix establish some implications of affiliation.  We use these implications to establish 
Lemma \ref{lem:strictaux}, which enters the proof of Lemma \ref{lem:p_v}.

Let $f\colon \mathbb R^2\rightarrow \mathbb R$, written $f(x,y)$, be affiliated.  The following lemma indicates that the variable $x$ is less likely to take on large values given $\underline{y}$ than given $\overline{y}$.    Equivalently, the distribution of $x$ given $\overline y$ first order stochastically dominates the distribution of $x$ given $\underline y$.  

\begin{lemma}\label{lem:usualorder}
If $f\colon \mathbb R^2\rightarrow \mathbb R$ is affiliated, then for every $\tilde{x}$
	\[
	\int_{-\infty}^{\tilde{x}} f(x\mid \underline{y}) \,d x \geq
	\int_{-\infty}^{\tilde{x}} f(x\mid \overline{y}) \,d x\,,
	\]
	and
	\[
	\int_{\tilde{x}}^{+\infty} f(x\mid \underline{y}) \,d x \leq
	\int_{\tilde{x}}^{+\infty} f(x\mid \overline{y}) \,d x\,.
	\]
\end{lemma}

\paragraph{Proof.}
Because $f$ is affiliated, if $\overline{y} > \underline{y}$ and
$x' > \hat{x}$, then
\[
f(x'\mid \overline{y}) f(\hat{x}\mid
\underline{y}) \geq f(x'\mid \underline{y})
f(\hat{x}\mid \overline{y})\,.
\]
For given $\tilde{x}$, integrate over $\hat{x}$ to get
\[
f(x'\mid \overline{y}) \int_{-\infty}^{\tilde{x}}
f(\hat{x}\mid \underline{y}) \,d \hat{x} \geq
f(x'\mid \underline{y}) \int_{-\infty}^{\tilde{x}}
f(\hat{x}\mid \overline{y})\,d \hat{x}\,.
\]
Similarly, integrating over $x'$ yields
\[
\int_{\tilde{x}}^{+\infty} f(x'\mid \overline{y}) \,d x'
\int_{-\infty}^{\tilde{x}} f(\hat{x}\mid \underline{y}) \,d \hat{x}
\geq \int_{\tilde{x}}^{+\infty} f(x'\mid \underline{y})
\int_{-\infty}^{\tilde{x}} f(\hat{x}\mid \overline{y})\,d \hat{x}\,.
\]
Therefore,
\[
\frac{\int_{-\infty}^{\tilde{x}} f(x\mid \underline{y}) \,dx}
{\int_{\tilde{x}}^{+\infty} f(x\mid \underline{y}) \,dx} \geq
\frac{\int_{-\infty}^{\tilde{x}} f(x\mid \overline{y})\,d
	x}{\int_{\tilde{x}}^{+\infty} f(x\mid \overline{y}) \,d x}\,.
\]
Since
\[
\int_{-\infty}^{+\infty} f(x\mid \underline{y})
\,d x = \int_{-\infty}^{+\infty}
f(x\mid \overline{y})\,d x = 1\,,
\]
it follows that
\[
\int_{-\infty}^{\tilde{x}} f(x\mid \underline{y}) \,d
x \geq \int_{-\infty}^{\tilde{x}} f(x\mid
\overline{y}) \,d x\,,
\]
and
\[
\int_{\tilde{x}}^{+\infty} f(x\mid \underline{y}) \,d x \leq
\int_{\tilde{x}}^{+\infty} f(x\mid \overline{y}) \,d x\,.
\]
\hfill\rule{.1in}{.1in}\bigskip

Lemma \ref{cor:expec} records two immediate consequences of Lemma~\ref{lem:usualorder}. 

\begin{lemma}\label{cor:expec}
If $f\colon \mathbb R^2\rightarrow \mathbb R$ is affiliated and $g\colon \mathbb R\rightarrow \mathbb R$ is a decreasing
	integrable function, then
	\begin{equation}\label{dive}
	\int_{-\infty}^{+\infty} g(x)f(x\mid \underline{y}) \,d x \geq
	\int_{-\infty}^{+\infty} g(x)f(x\mid \overline{y}) \,d x\,.
	\end{equation}
	Likewise, if $f$ is affiliated and $g$ is an increasing
	integrable function, then
	\begin{equation}\label{bomber}
	\int_{-\infty}^{+\infty} g(x)f(x\mid \underline{y}) \,d x \leq
	\int_{-\infty}^{+\infty} g(x)f(x\mid \overline{y}) \,d x\,.
	\end{equation}
\end{lemma}

\paragraph{Proof.}
First, by Lemma~\ref{lem:usualorder},
\begin{equation}\label{eq:lower}
	\Exp[\one_L(x)\mid \underline{y}]\geq \Exp[\one_L(x)\mid \overline{y}]\,,
\end{equation}
where $\one_L$ is the indicator function of any lower set $L =
(-\infty, c]$. From \eqref{eq:lower} it follows that
\begin{equation}\label{eq:step}
	\Exp\left[\sum_{k=1}^m a_k\one_{L_k}(x) + b\mid \underline{y}\right]\geq
	\Exp\left[\sum_{k=1}^m a_k \one_{L_k}(x) + b\mid \overline{y}\right]\,,
\end{equation}
for every $a_k\geq 0$, $k=1, \ldots m$, and $b\in \R$. Given any
decreasing function $g\colon \R\to \R$, it is possible to write a
sequence of lower sets $L_1, \ldots, L_m$ and numbers
$a_1, \ldots, a_m, b$ such that, as $m$ goes to infinity, equation
\eqref{eq:step} converges to (as long as the expectations exist):
\[
\Exp[g(x)\mid \underline{y}]\geq \Exp[g(x)\mid \overline{y}],
\]
giving \eqref{dive}.

The argument for \eqref{bomber} proceeds analogously.  By Lemma~\ref{lem:usualorder},
\begin{equation}\label{eq:upper}
	\Exp[\one_U(x)\mid \underline{y}]\leq \Exp[\one_U(x)\mid \overline{y}]\,,
\end{equation}
where $\one_U$ is the indicator function of any upper set $U =
[c, +\infty)$. From \eqref{eq:upper} it follows that
\begin{equation}\label{eq:step2}
	\Exp\left[\sum_{k=1}^m a_k\one_{U_k}(x) + b\mid \underline{y}\right]\leq
	\Exp\left[\sum_{k=1}^m a_k \one_{U_k}(x) + b\mid \overline{y}\right]\,,
\end{equation}
for every $a_k\geq 0$, $k=1, \ldots m$, and $b\in \R$. Given any
increasing function $g\colon \R\to \R$, it is possible to write a
sequence of upper sets $U_1, \ldots, U_m$ and numbers
$a_1, \ldots, a_m, b$ such that, as $m$ goes to infinity, equation
\eqref{eq:step2} converges to (as long as the expectations exist):
\[
\Exp[g(x)\mid \underline{y}]\leq \Exp[g(x)\mid \overline{y}]\,.
\]
\hfill\rule{.1in}{.1in}

\bigskip

We use the following lemma in the proof of Lemma \ref{lem:p_v}.

\begin{lemma}\label{lem:strictaux}
	Suppose $[\underline{x}, x']\subseteq \R^{I-1}$ and let the function 
	$g\colon [\underline{x}, x']\to \R$ be strictly positive,
	that is $g(x)> 0$ for every $x$, and decreasing in each of its
	arguments $x_i$. If the density $f\colon \mathbb R^{I-1}\times \mathbb R\rightarrow \mathbb R$ is strictly affiliated and has support $[\underline{x}, \overline{x}]\subset \mathbb R^{I=1}$ for
	every $y\in \mathbb R$, then the function $h$ defined by
	\[
	h(x',y) = \int_{[\underline{x},x']} g(x) f(x\mid y) \,d x
	\]
	is strictly decreasing in $y$ for every
	$x'$ such that $\underline{x} < x' < \overline{x}$.
\end{lemma}

\paragraph{Proof.}
By the Fubini-Tonelli theorem, we can write
\[
\int_{[\underline{x},\overline{x}]} g(x) f(x\mid y) \,d x =
\int_{\underline{x}_{I-1}}^{x'_{I-1}} \cdots
\int_{\underline{x}_1}^{x'_1} g(x) f(x\mid y) \,d
x_1\cdots d x_n\,.
\]
Because $f$ is strictly affiliated, if
$\overline{y} > \underline{y}$ and $\tilde{x}_1 > \hat{x}_1$,
then
\[
f(\tilde{x}_1,x_{-1}\mid \overline{y}) f(\hat{x}_1,x_{-1}\mid
\underline{y}) > f(\tilde{x}_1,x_{-1}\mid \underline{y})
f(\hat{x}_1,x_{-1}\mid \overline{y})\,.
\]
Multiplying both sides by
$g(\tilde{x}_1,x_{-1}) g(\hat{x}_1,x_{-1})$ produces
\begin{multline*}
	g(\tilde{x}_1,x_{-1}) f(\tilde{x}_1,x_{-1}\mid \overline{y})
	g(\hat{x}_1,x_{-1})
	f(\hat{x}_1,x_{-1}\mid \underline{y}) > \\
	g(\tilde{x}_1,x_{-1}) f(\tilde{x}_1,x_{-1}\mid \underline{y})
	g(\hat{x}_1,x_{-1}) f(\hat{x}_1,x_{-1}\mid \overline{y})\,.
\end{multline*}
For given $x_1$, integrate over $\hat{x}_1$ to get
\begin{multline*}
	g(\tilde{x}_1,x_{-1}) f(\tilde{x}_1,x_{-1}\mid \overline{y})
	\int_{\underline{x}_1}^{x_1} g(\hat{x}_1,x_{-1})
	f(\hat{x}_1,x_{-1}\mid \underline{y}) \,d \hat{x}_1 > \\
	g(\tilde{x}_1,x_{-1}) f(\tilde{x}_1,x_{-1}\mid \underline{y})
	\int_{\underline{x}_1}^{x_1} g(\hat{x}_1,x_{-1})
	f(\hat{x}_1,x_{-1}\mid \overline{y})\,d \hat{x}_1\,.
\end{multline*}
Integrating over $\tilde{x}_1$ yields
\begin{multline*}
	\int_{x_1}^{\overline{x}_1} g(\tilde{x}_1,x_{-1}) f(\tilde{x}_1,x_{-1}\mid
	\overline{y}) \,d \tilde{x}_1 \int_{\underline{x}_1}^{x_1}
	g(\hat{x}_1,x_{-1})
	f(\hat{x}_1,x_{-1}\mid \underline{y}) \,d \hat{x}_1 > \\
	\int_{x_1}^{\overline{x}_1} g(\tilde{x}_1,x_{-1}) f(\tilde{x}_1,x_{-1}\mid
	\underline{y}) \int_{\underline{x}_1}^{x_1} g(\hat{x}_1,x_{-1})
	f(\hat{x}_1,x_{-1}\mid \overline{y})\,d \hat{x}_1\,.
\end{multline*}
Therefore,
\[
\frac{\int_{\underline{x}_1}^{x_1} g(\tilde{x}_1,x_{-1})
	f(\tilde{x}_1,x_{-1}\mid \underline{y}) \,d \tilde{x}_1}
{\int_{x_1}^{\overline{x}_1} g(\tilde{x}_1,x_{-1}) f(\tilde{x}_1,x_{-1}\mid
	\underline{y}) \,d \tilde{x}_1} >
\frac{\int_{\underline{x}_1}^{x_1} g(\tilde{x}_1,x_{-1})
	f(\tilde{x}_1,x_{-1}\mid \overline{y})\,d
	\tilde{x}_1}{\int_{x_1}^{\overline{x}_1} g(\tilde{x}_1,x_{-1})
	f(\tilde{x}_1,x_{-1}\mid \overline{y}) \,d \tilde{x}_1}\,.
\]
By Lemma~\ref{cor:expec},
\[
\int_{\underline{x}_1}^{\overline{x}_1} g(\tilde{x}_1,x_{-1})
f(\tilde{x}_1,x_{-1}\mid \underline{y}) \,d \tilde{x}_1 \geq
\int_{\underline{x}_1}^{\overline{x}_1} g(\tilde{x}_1,x_{-1})
f(\tilde{x}_1,x_{-1}\mid \overline{y})\,d \tilde{x}_1\,.
\]
Therefore,
\[
\int_{\underline{x}_1}^{x_1} g(\tilde{x}_1,x_{-1})
f(\tilde{x}_1,x_{-1}\mid \underline{y}) \,d \tilde{x}_1 >
\int_{\underline{x}_1}^{x_1} g(\tilde{x}_1,x_{-1})
f(\tilde{x}_1,x_{-1}\mid \overline{y}) \,d \tilde{x}_1\,,
\]
that is, the function
$\int_{\underline{x}_1}^{x_1} g(\tilde{x}_1,x_{-1})
f(\tilde{x}_1,x_{-1}\mid y) \,d \tilde{x}_1$ is strictly decreasing
in $y$ for every $x_1$.

The proof proceeds by induction on the dimension of $\R^{I-1}$. Suppose
\[
\int_{\underline{x}_{k-1}}^{x_{k-1}} \cdots
\int_{\underline{x}_1}^{x_1} g(\tilde{x}_1, \ldots,
\tilde{x}_{k-1}, x_{-1\cdots k-1}) f(\tilde{x}_1, \ldots
\tilde{x}_{k-1}, x_{-1\cdots k-1}\mid y) \,d \tilde{x}_1\cdots
d\tilde{x}_{k-1}
\]
is strictly decreasing in $y$ for every $(x_1, \ldots,
x_{k-1})$. For every $\overline{y} > \underline{y}$ and every
$\tilde{x}_k$
\begin{multline*}
	\int_{\underline{x}_{k-1}}^{x_{k-1}} \cdots
	\int_{\underline{x}_1}^{x_1} g(\tilde{x}_1, \ldots,
	\tilde{x}_{k-1}, \tilde{x}_k, x_{-1\cdots k}) f(\tilde{x}_1,
	\ldots, \tilde{x}_{k-1}, \tilde{x}_k, x_{-1\cdots k}\mid
	\underline{y}) \,d \tilde{x}_1\cdots
	d\tilde{x}_{k-1} > \\
	\int_{\underline{x}_{k-1}}^{x_{k-1}} \cdots
	\int_{\underline{x}_1}^{x_1} g(\tilde{x}_1, \ldots,
	\tilde{x}_{k-1}, \tilde{x}_k, x_{-1\cdots k}) f(\tilde{x}_1,
	\ldots, \tilde{x}_{k-1}, \tilde{x}_k, x_{-1\cdots k}\mid
	\overline{y}) \,d \tilde{x}_1\cdots d\tilde{x}_{k-1}\,.
\end{multline*}
Monotonicity of the integral and the fact that $f$ has support
$[\underline{x}, \overline{x}]$ imply that for every $x_k$
\begin{multline*}
	\int_{\underline{x}_k}^{x_k} \cdots \int_{\underline{x}_1}^{x_1}
	g(\tilde{x}_1, \ldots, \tilde{x}_k, x_{-1\cdots k}) f(\tilde{x}_1,
	\ldots, \tilde{x}_k, x_{-1\cdots k}\mid \underline{y}) \,d
	\tilde{x}_1\cdots
	d\tilde{x}_k > \\
	\int_{\underline{x}_k}^{x_k} \cdots \int_{\underline{x}_1}^{x_1}
	g(\tilde{x}_1, \ldots, \tilde{x}_k, x_{-1\cdots k}) f(\tilde{x}_1,
	\ldots, \tilde{x}_k, x_{-1\cdots k}\mid \overline{y}) \,d
	\tilde{x}_1\cdots d\tilde{x}_k\,.
\end{multline*}
Therefore,
$\int_{\underline{x}_{I-1}}^{x'_{I-1}} \cdots \int_{\underline{x}_1}^{x'_1}
g(\tilde{x}) f(\tilde{x}\mid y) \,d \tilde{x}_1\cdots d\tilde{x}_n$
is strictly decreasing in $y$ for every $x' > \underline{x}$. A
second application of the Fubini-Tonelli theorem completes the
proof.
\hfill\rule{.1in}{.1in}

\subsection{Details, Proof of Lemma \ref{lem:p_logsup}}\label{whiteboard}

\begin{lemma}\label{lem:logspm_strict}
	Suppose $f$ is strictly affiliated and $f(\blank\mid y)$ has support
	$[\underline{x}, \overline{x}]^{I-1}$ for every $y$. Suppose also that
	$g\colon [\underline{x}, \overline{x}]^{I-1}\to \R_+$ and
	$g'\colon [\underline{x}, \overline{x}]^{I-1}\to \R_+$ are two
	nonnegative functions such that
	\[
	g(\tilde{x}\vee \hat{x}) g'(\tilde{x}\wedge \hat{x}) \geq
	g(\tilde{x}) g'(\hat{x})\,,
	\]
	for every $\tilde{x}$ and $\hat{x}$, with strict inequality on a
	set with positive Lebesgue measure. Then
	\begin{align*}
		& \int_{[\underline{x}, \overline{x}]^{I-1}} g(x) f(x\mid \overline{y})
		\, dx \int_{[\underline{x}, \overline{x}]^{I-1}} g'(x) f(x\mid
		\underline{y}) \, dx \\
		& \qquad\qquad >~~ \int_{[\underline{x}, \overline{x}]^{I-1}}
		g'(x) f(x\mid \overline{y}) \, dx \int_{[\underline{x},
			\overline{x}]^{I-1}} g(x) f(x\mid \underline{y}) \, dx\,,
	\end{align*}
	for every $\overline{y} > \underline{y}$.
\end{lemma}

\paragraph{Proof.}
By the Fubini-Tonelli theorem, we can write
\[
\int_{[\underline{x},\overline{x}]} g(x) f(x\mid y) \,d x =
\int_{\underline{x}_{I-1}}^{x'_{I-1}} \cdots
\int_{\underline{x}_1}^{x'_1} g(x) f(x\mid y) \,d
x_1\cdots d x_n\,,
\]
and
\[
\int_{[\underline{x},\overline{x}]} g'(x) f(x\mid y) \,d x =
\int_{\underline{x}_{I-1}}^{x'_{I-1}} \cdots
\int_{\underline{x}_1}^{x'_1} g'(x) f(x\mid y) \,d
x_1\cdots d x_n\,.
\]
Because $f$ is strictly affiliated, if
$\overline{y} > \underline{y}$ and $\tilde{x}_1 > \hat{x}_1$,
then
\[
f(\tilde{x}_1,x_{-1}\mid \overline{y}) f(\hat{x}_1,x_{-1}\mid
\underline{y}) > f(\tilde{x}_1,x_{-1}\mid \underline{y})
f(\hat{x}_1,x_{-1}\mid \overline{y})\,.
\]
Further, if $\tilde{x}_1 > \hat{x}_1$, then
\[
g(\tilde{x}_1, x_{-1}) g'(\hat{x}, x_{-1}) \geq
g(\hat{x}_1, x_{-1}) g'(\tilde{x}_1, x_{-1})\,.
\]
Therefore
\begin{multline*}
	g(\tilde{x}_1,x_{-1}) g'(\hat{x}_1, x_{-1}) [f(\tilde{x}_1,x_{-1}\mid
	\overline{y}) f(\hat{x}_1,x_{-1}\mid \underline{y}) - f(\hat{x}_1,
	x_{-1}\mid \overline{y}) f(\tilde{x}_1, x_{-1}\mid \underline{y})]
	\geq \\
	g(\hat{x}_1,x_{-1}) g'(\tilde{x}_1, x_{-1}) [f(\tilde{x}_1,x_{-1}\mid
	\overline{y}) f(\hat{x}_1,x_{-1}\mid \underline{y}) - f(\hat{x}_1,
	x_{-1}\mid \overline{y}) f(\tilde{x}_1, x_{-1}\mid \underline{y})]\,,
\end{multline*}
with the inequality being strict as long as $g(\tilde{x}_1, x_{-1})
g'(\hat{x}, x_{-1}) > g(\hat{x}_1, x_{-1}) g'(\tilde{x}, x_{-1})$.
Rearranging and integrating over $\hat{x}_1$ yields
\begin{multline*}
	\int_{\underline{x}_1}^{\tilde{x}_1} g(\tilde{x}_1,x_{-1})
	g'(\hat{x}_1, x_{-1}) f(\tilde{x}_1,x_{-1}\mid \overline{y})
	f(\hat{x}_1,x_{-1}\mid \underline{y}) \,d \hat{x}_1 + \\
	\int_{\underline{x}_1}^{\tilde{x}_1}  g(\hat{x}_1,x_{-1})
	g'(\tilde{x}_1, x_{-1}) f(\hat{x}_1, x_{-1}\mid \overline{y})
	f(\tilde{x}_1, x_{-1}\mid \underline{y})] \,d \hat{x}_1 \geq \\
	\int_{\underline{x}_1}^{\tilde{x}_1}  g(\hat{x}_1,x_{-1})
	g'(\tilde{x}_1, x_{-1}) f(\tilde{x}_1,x_{-1}\mid\overline{y})
	f(\hat{x}_1,x_{-1}\mid \underline{y}) \,d \hat{x}_1 + \\
	\int_{\underline{x}_1}^{\tilde{x}_1} g(\tilde{x}_1,x_{-1})
	g'(\hat{x}_1, x_{-1}) f(\hat{x}_1, x_{-1}\mid \overline{y})
	f(\tilde{x}_1, x_{-1}\mid \underline{y}) \,d \hat{x}_1\,.
\end{multline*}
Integrating over $\tilde{x}_1$ yields
\begin{multline*}
	\int_{\underline{x}_1}^{\overline{x}_1}
	\int_{\underline{x}_1}^{\tilde{x}_1} g(\tilde{x}_1,x_{-1})
	g'(\hat{x}_1, x_{-1}) f(\tilde{x}_1,x_{-1}\mid \overline{y})
	f(\hat{x}_1,x_{-1}\mid \underline{y}) \,d \hat{x}_1 \,d \tilde{x}_1 + \\
	\int_{\underline{x}_1}^{\overline{x}_1}
	\int_{\underline{x}_1}^{\tilde{x}_1}  g(\hat{x}_1,x_{-1})
	g'(\tilde{x}_1, x_{-1}) f(\hat{x}_1, x_{-1}\mid \overline{y})
	f(\tilde{x}_1, x_{-1}\mid \underline{y})] \,d \hat{x}_1 \,d \tilde{x}_1 \geq \\
	\int_{\underline{x}_1}^{\overline{x}_1}
	\int_{\underline{x}_1}^{\tilde{x}_1}  g(\hat{x}_1,x_{-1})
	g'(\tilde{x}_1, x_{-1}) f(\tilde{x}_1,x_{-1}\mid\overline{y})
	f(\hat{x}_1,x_{-1}\mid \underline{y}) \,d \hat{x}_1 \,d
	\tilde{x}_1 + \\
	\int_{\underline{x}_1}^{\overline{x}_1}
	\int_{\underline{x}_1}^{\tilde{x}_1} g(\tilde{x}_1,x_{-1})
	g'(\hat{x}_1, x_{-1}) f(\hat{x}_1, x_{-1}\mid \overline{y})
	f(\tilde{x}_1, x_{-1}\mid \underline{y}) \,d \hat{x}_1 \,d \tilde{x}_1\,,
\end{multline*}
or equivalently,
\begin{multline*}
	\int_{\underline{x}_1}^{\overline{x}_1}
	g(\tilde{x}_1,x_{-1}) f(\tilde{x}_1,x_{-1}\mid \overline{y})
	\left[ \int_{\underline{x}_1}^{\tilde{x}_1}  g'(\hat{x}_1, x_{-1}) 
	f(\hat{x}_1,x_{-1}\mid \underline{y}) \,d \hat{x}_1 + \right. \\
	\left. \int_{\tilde{x}_1}^{\overline{x}_1} g'(\hat{x}_1, x_{-1}) 
	f(\hat{x}_1, x_{-1}\mid \underline{y}) \,d \hat{x}_1 \right] \,d
	\tilde{x}_1 \geq \\
	\int_{\underline{x}_1}^{\overline{x}_1}
	g'(\tilde{x}_1, x_{-1}) f(\tilde{x}_1,x_{-1}\mid\overline{y})
	\left[ \int_{\underline{x}_1}^{\tilde{x}_1}  g(\hat{x}_1,x_{-1})
	f(\hat{x}_1,x_{-1}\mid \underline{y}) \,d \hat{x}_1 + \right. \\
	\left. \int_{\tilde{x}_1}^{\overline{x}_1} g(\hat{x}_1,x_{-1})
	f(\hat{x}_1, x_{-1}\mid \underline{y}) \,d \hat{x}_1 \right] \,d \tilde{x}_1\,,
\end{multline*}
which implies
\begin{multline*}
	\int_{\underline{x}_1}^{\overline{x}_1}
	g(\tilde{x}_1,x_{-1}) f(\tilde{x}_1,x_{-1}\mid \overline{y}) \,d \tilde{x}_1
	\int_{\underline{x}_1}^{\overline{x}_1}  g'(\hat{x}_1, x_{-1}) 
	f(\hat{x}_1,x_{-1}\mid \underline{y}) \,d \hat{x}_1 \geq \\
	\int_{\underline{x}_1}^{\overline{x}_1}
	g'(\tilde{x}_1, x_{-1}) f(\tilde{x}_1,x_{-1}\mid\overline{y}) \,d
	\tilde{x}_1 \int_{\underline{x}_1}^{\overline{x}_1}  g(\hat{x}_1,x_{-1})
	f(\hat{x}_1,x_{-1}\mid \underline{y}) \,d \hat{x}_1 \,.
\end{multline*}
Further, because $g(\tilde{x}_1, x_{-1}) g'(\hat{x}_1, x_{-1}) >
g(\hat{x}_1, x_{-1}) g'(\tilde{x}_1, x_{-1})$ on a set of positive
Lebesgue measure and $f(\blank\mid y)$ has support $[\underline{x},
\overline{x}]^{I-1}$ for every $y$, the inequality is strict.

The proof proceeds by induction on the dimension of $\R^n$. Suppose
\begin{multline*}
	\int_{\underline{x}_{k-1}}^{\overline{x}_{k-1}} \cdots
	\int_{\underline{x}_1}^{\overline{x}_1} g(\tilde{x}_1, \ldots,
	\tilde{x}_{k-1}, \tilde{x}_k, x_{-1\cdots k}) f(\tilde{x}_1,
	\ldots, \tilde{x}_{k-1}, \tilde{x}_k, x_{-1\cdots k}\mid
	\overline{y}) \,d \tilde{x}_1\cdots
	d\tilde{x}_{k-1} \\
	\int_{\underline{x}_{k-1}}^{\overline{x}_{k-1}} \cdots
	\int_{\underline{x}_1}^{\overline{x}_1} g'(\tilde{x}_1, \ldots,
	\tilde{x}_{k-1}, \tilde{x}_k, x_{-1\cdots k}) f(\tilde{x}_1,
	\ldots, \tilde{x}_{k-1}, \tilde{x}_k, x_{-1\cdots k}\mid
	\underline{y}) \,d \tilde{x}_1\cdots
	d\tilde{x}_{k-1} > \\
	\int_{\underline{x}_{k-1}}^{\overline{x}_{k-1}} \cdots
	\int_{\underline{x}_1}^{\overline{x}_1} g'(\tilde{x}_1, \ldots,
	\tilde{x}_{k-1}, \tilde{x}_k, x_{-1\cdots k}) f(\tilde{x}_1,
	\ldots, \tilde{x}_{k-1}, \tilde{x}_k, x_{-1\cdots k}\mid
	\overline{y}) \,d \tilde{x}_1\cdots
	d\tilde{x}_{k-1} \\
	\int_{\underline{x}_{k-1}}^{\overline{x}_{k-1}} \cdots
	\int_{\underline{x}_1}^{\overline{x}_1} g(\tilde{x}_1, \ldots,
	\tilde{x}_{k-1}, \tilde{x}_k, x_{-1\cdots k}) f(\tilde{x}_1,
	\ldots, \tilde{x}_{k-1}, \tilde{x}_k, x_{-1\cdots k}\mid
	\underline{y}) \,d \tilde{x}_1\cdots
	d\tilde{x}_{k-1}\,.
\end{multline*}
Monotonicity of the integral and the fact that $f$ has support
$[\underline{x}, \overline{x}]$ imply that for every $x_k$
\begin{multline*}
	\int_{\underline{x}_k}^{\overline{x}_k} \cdots
	\int_{\underline{x}_1}^{\overline{x}_1} g(\tilde{x}_1, \ldots,
	\tilde{x}_k, x_{-1\cdots k}) f(\tilde{x}_1, \ldots, \tilde{x}_k,
	x_{-1\cdots k}\mid \underline{y}) \,d \tilde{x}_1\cdots
	d\tilde{x}_k \\
	\int_{\underline{x}_k}^{\overline{x}_k} \cdots
	\int_{\underline{x}_1}^{\overline{x}_1} g(\tilde{x}_1, \ldots,
	\tilde{x}_k, x_{-1\cdots k}) f(\tilde{x}_1, \ldots, \tilde{x}_k,
	x_{-1\cdots k}\mid \underline{y}) \,d \tilde{x}_1\cdots
	d\tilde{x}_k > \\
	\int_{\underline{x}_k}^{\overline{x}_k} \cdots
	\int_{\underline{x}_1}^{\overline{x}_1} g(\tilde{x}_1, \ldots,
	\tilde{x}_k, x_{-1\cdots k}) f(\tilde{x}_1, \ldots, \tilde{x}_k,
	x_{-1\cdots k}\mid \overline{y}) \,d \tilde{x}_1\cdots d\tilde{x}_k \\
	\int_{\underline{x}_k}^{\overline{x}_k} \cdots
	\int_{\underline{x}_1}^{\overline{x}_1} g(\tilde{x}_1, \ldots,
	\tilde{x}_k, x_{-1\cdots k}) f(\tilde{x}_1, \ldots, \tilde{x}_k,
	x_{-1\cdots k}\mid \overline{y}) \,d \tilde{x}_1\cdots d\tilde{x}_k\,.
\end{multline*}
A second application of the Fubini-Tonelli theorem completes the
proof.
\hfill\rule{.1in}{.1in}

\subsection{Proof of Lemma \ref{porpoise}}\label{walras}

\noindent[\ref{porpoise}.1]	For every $n$, define the function $h^n\colon [0,S]\to \R_+$ by
\[
h^n(s_i) = p(\beta^n_i(s_i), \beta^n_{-i}\mid s_i)
\omega^n_i(\beta^n_i(s_i)),
\]
and the function $h\colon [0,S]\to \R_+$ by
\[
h(s_i) = p(\beta_i(s_i), \beta_{-i}\mid s_i)
\omega_i(\beta_i(s_i)) .
\]
Since $(\beta^n)_n=(\beta^n_i, \beta^n_{-i})_n$ converges to
$\beta=(\beta_i, \beta_{-i})$ in the $L_1$-norm, there exists a
subsequence $(\beta^{n_{\ell}})_{n_{\ell}}$ of $(\beta^n)_n$ such that
$\beta^{n_{\ell}}_j(s_j)$ converges to $\beta_j(s_j)$ for every~$j$ and
$\mu$-almost every $s_j$ (Aliprantis and Border \cite[Theorem~13.6, p.~465]{AandB2006}). Since $B_i$
is finite, the function $p(b_i, \beta_{-i}\mid s_i)$  is
continuous in $b_i$. Moreover, by Lemma~\ref{country}.1, the
function $p(b_i, \beta_{-i}\mid s_i)$ is continuous in
$\beta_{-i}$. Therefore
$p(\beta^{n_{\ell}}_i(s_i), \beta^{n_{\ell}}_{-i}\mid s_i)$ converges to
$p(\beta_i(s_i), \beta_{-i}\mid s_i)$ for $\mu$-almost every
$s_i$. Further, the composite functions
$\omega^{n_{\ell}}_i(\beta^{n_{\ell}}_i(s_i))$ also converge to
$\omega_i(\beta_i(s_i))$
for $\mu$-almost every $s_i$. Therefore,  $h^{n_{\ell}}(s_i)$
converges to $h(s_i)$ for $\mu$-almost every $s_i$. By the Dominated
Convergence Theorem (Aliprantis and Border \cite[Theorem~11.21, p.~415]{AandB2006}), it
follows that $\Pi^A_i(\omega^{n_{\ell}}_i,\beta^{n_{\ell}})$
converges to $\Pi^A_i(\omega_i,\beta)$. Because these spaces
are Hausdorff, this completes the proof.

[\ref{porpoise}.2]
For each $n$, define the function $h^n\colon [0,S]\to \R$ by
\[
h^n(s_i) = \pi_i(\beta^n_i(s_i),\beta^n_{-i}\mid s_i) - p(\beta^n_i(s_i), \beta^n_{-i}\mid s_i) \omega^n_i(\beta^n_i(s_i)) ,
\]
and the function $h\colon [0,S]\to \R$ by
\[
h(s_i)=\pi_i(\beta_i(s_i),\beta_{-i}\mid s_i) - p(\beta_i(s_i), \beta_{-i}\mid s_i) \omega_i(\beta_i(s_i)) .
\]
Since $(\beta^n)_n=(\beta^n_i, \beta^n_{-i})_n$ converges to $\beta=(\beta_i, \beta_{-i})$ in the $L_1$-norm, there exists a subsequence $(\beta^{n_{\ell}})_{n_{\ell}}$ of $\beta^n$ such that $\beta^{n_{\ell}}_j(s_j)$ converges to $\beta_j(s_j)$ for every~$j$ and $\mu$-almost every $s_j$ (Aliprantis and Border \cite[Theorem~13.6, p.~465]{AandB2006}). Since $B_i$ is finite, both functions $p(b_i, \beta_{-i}\mid s_i)$ and $\pi_i(b_i,\beta_{-i}\mid s_i)$ are continuous in $b_i$. Moreover, by Lemmas \ref{country}.1 and \ref{country}.2, the probability $p(b_i, \beta_{-i}\mid s_i)$ and the {\em interim} payoff $\pi_i(b_i,\beta_{-i}\mid s_i)$ are continuous in $\beta_{-i}$.  Therefore $p(\beta^{n_{\ell}}_i(s_i), \beta^{n_{\ell}}_{-i}\mid s_i)$ and $\pi_i(\beta^{n_{\ell}}_i(s_i), \beta^{n_{\ell}}_{-i}\mid s_i)$ converge respectively to $p(\beta_i(s_i), \beta_{-i}\mid s_i)$ and $\pi_i(\beta_i(s_i),\beta_{-i}\mid s_i)$ for $\mu$-almost every $s_i$. Further, the composite functions $\omega^{n_{\ell}}_i(\beta^{n_{\ell}}_i(s_i))$ also converge to $\omega_i(\beta_i(s_i))$ for $\mu$-almost every $s_i$. Therefore, $h^{n_{\ell}}(s_i)$ converges to $h(s_i)$ for $\mu$-almost every $s_i$. By the Dominated Convergence Theorem (Aliprantis and Border \cite[Theorem~11.21, p.~415]{AandB2006}), it follows that $\Pi^P_i(\omega^{n_{\ell}}_i,\beta^{n_{\ell}})$ converges to $\Pi^P_i(\omega_i,\beta)$. Because these spaces are Hausdorff, this completes the proof.
\hfill\rule{.1in}{.1in}

\subsection{Proof of Lemma \ref{sand}}\label{piper}

The proof proceeds by
construction.  Label bids in the image $\beta_i([0,S])$ of $[0,S]$ under $\beta_i$ by
$\{b_i^1, \ldots, b_i^K\}$, where $b_i^{k-1} < b_i^k$
for every $k=2, \ldots, K$.  If every bid is placed with positive probability under $\beta_i$, this will be the set $B_i=\{b_i^0,\ldots, b_i^{|B-i|-1}\}$, but otherwise will be a strict subset of $B_i$.   

For every~$i$, if $\beta_i$ is a constant function, then let $\omega_i(b_i) = 0$ for every $b_i\in
B_i$. 

If $\beta_i$ is not constant, then define $\omega_i$
as follows.
Let $g(b_i^K) = 1$, and define $g(b_i^k)$, for $k=1,\ldots, K-1$,
recursively by
\[
g(b_i^k) 
= 
\frac{p(b_i^{k+1}, \beta_{-i} \mid s_i^{k+1})}
{p(b_i^k, \beta_{-i} \mid  	s_i^{k+1})} 
g(b_i^{k+1})\,.
\]
Further, for every $b_i\notin \beta_i([0,S])$, let
\[
g(b_i) =
\begin{cases}
	0 & \text{if } b_i > b_i^k \text{ for every } k \\
	\max \{g(b_i^k)\colon b_i^k\geq b_i\} & \text{otherwise} 
\end{cases}.
\]
Finally, let $\omega_i(b_i) = \alpha g(b_i)$, where
\[
\alpha = \frac{c_i}{\int^S_0 p(\beta_i(s_i), \beta_{-i}\mid
	s_i) g(\beta_i(s_i)) f(s_i) \,d s_i - \max_{b_i\in B_i}
	\int^S_0 p(b_i, \beta_{-i}\mid s_i) g(b_i) f(s_i)
	\,d s_i}\,.
\]

By Lemma~\ref{lem:p_v},
$p(b_i^{k+1}, \beta_i \mid s_i^{k+1}) \geq p(b_i^k,
\beta_i \mid s_i^{k+1})$. Thus $\omega_i$, as
defined above, satisfies the following inequality for every
$k < k'$ such that $\omega_i(b_i^{k'}) > 0$,
\[
\frac{\omega_i(b_i^k)}{\omega_i(b_i^{k'})} 
= 
\prod_{j=k+1}^{k'}
\frac{p(b_i^j, \beta_{-i} \mid s_i^{j})}
{p(b_i^{j-1}, \beta_{-i} \mid s_i^{j})} 
\geq 1\,.
\]
Therefore for every~$i$, the function $\omega_i$ is decreasing. Also, by construction, due to the scaling factor $\alpha$, given $\beta_{-i}$, the pair $(\omega_i, \beta_i)$ satisfies agent~$i$'s information gathering constraint. Finally, to check that $\beta_i(s_i) \in \arg\max_{b_i} p(b_i, \beta_{-i} \mid s_i) \omega_i(b_i)$,
suppose that is not the case. Then there exists $b_i\in B_i$ such that 
%
%
\[
p(b_i, \beta_{-i} \mid s_i) \omega_i(b_i) > p(\beta_i(s_i), \beta_{-i}
\mid s_i) \omega_i(\beta_i(s_i))\,.
\]
There exists a bid $b_i^k$ such that $\omega_i(b_i) = \omega_i(b_i^k)$, and
$b_i^{k'}$, with $k'\neq k$, such that $\beta_i(s_i) = b_i^{k'}$.

Suppose first that $b_i^{k'} > b_i^k$. In this case,
\begin{align*}
	\omega_i(b_i^k)
	& = \prod_{j=k+1}^{k'} \frac{p(b_i^j, \beta_{-i} \mid
		s_i^{j})}{p(b_i^{j-1}, \beta_{-i}
		\mid s_i^{j})} \omega_i(b_i^{k'}) \\ 
	& \leq \prod_{j=k+1}^{k'} \frac{p(b_i^j, \beta_{-i} \mid
		s_i)}{p(b_i^{j-1}, \beta_{-i} \mid s_i)} \omega_i(b_i^{k'}) \\
	& = \frac{p(b_i^{k'}, \beta_{-i}\mid s_i)}{p(b_i^k, \beta_{-i}\mid
		s_i)} \omega_i(b_i^{k'}) \\
	& \leq \frac{p(b_i^{k'}, \beta_{-i}\mid s_i)}{p(b_i, \beta_{-i}\mid
		s_i)} \omega_i(b_i^{k'})\,,
\end{align*}
where the first inequality follows from Lemma~\ref{lem:p_logsup} and
the fact that $s_i\geq s_i^{j}$ for every $j$ with
$k \leq j \leq k'$, and the second inequality follows from
Lemma~\ref{lem:p_s} and the fact that $b_i\leq b_i^k$. Replacing
$\omega_i(b_i^k)$ with $\omega_i(b_i)$ and $b_i^{k'}$ with $\beta_i(s_i)$
yields
\[
\omega_i(b_i) \leq \frac{p(\beta_i(s_i), \beta_{-i}\mid s_i)}{p(b_i,
	\beta_{-i}\mid s_i)} \omega_i(\beta_i(s_i))\,,
\]
which is a contradiction.

Now suppose first that $b_i^{k'} < b_i^k$. In this case,
\begin{align*}
	\omega_i(b_i^{k'})
	& = \prod_{j=k'+1}^k \frac{p(b_i^j, \beta_{-i} \mid
		s_i^{j})}{p(b_i^{j-1}, \beta_{-i}
		\mid s_i^{j})} \omega_i(b_i^k) \\ 
	& \geq \prod_{j=k'+1}^k \frac{p(b_i^j, \beta_{-i} \mid
		s_i)}{p(b_i^{j-1}, \beta_{-i} \mid s_i)} \omega_i(b_i^k) \\
	& = \frac{p(b_i^k, \beta_{-i}\mid s_i)}{p(b_i^{k'}, \beta_{-i}\mid
		s_i)} \omega_i(b_i^k) \\
	& \geq \frac{p(b_i, \beta_{-i}\mid s_i)}{p(b_i^{k'}, \beta_{-i}\mid
		s_i)} \omega_i(b_i^k)\,,
\end{align*}
where the first inequality follows from Lemma~\ref{lem:p_logsup} and
the fact that $s_i\leq s_i^{j}$ for every $j$ with
$k' < j \leq k$, and the second inequality follows from
Lemma~\ref{lem:p_s} and the fact that $b_i\leq b_i^k$. Replacing
$\omega_i(b_i^k)$ with $\omega_i(b_i)$ and $b_i^{k'}$ with $\beta_i(s_i)$
yields
\[
\omega_i(\beta_i(s_i)) \geq \frac{p(b_i, \beta_{-i}\mid
	s_i)}{p(\beta_i(s_i), \beta_{-i}\mid s_i)} \omega_i(b_i)\,,
\]
which is a contradiction.
\hfill\rule{.1in}{.1in}

\subsection{Proof of Lemma \ref{fish}}\label{gondola}

\paragraph{Proof.}
We first show that the remuneration scheme implementing $\beta_i^{min}$, and hence inducing the agent to collect information at minimum cost, causes an uninformed agent to be indifferent over every bid.  Suppose $\beta_i^{min}\in \rm B_i^{min}(\beta_{-i})$, let $\omega_i^{min} = \omega_i(\beta_i^{min},\beta_{-i})$, and suppose  there are bids $b_i$ and $b_i'$ such that 
\[
\omega_i^{min}(b_i) q(b_i, \beta_{-i}) > \omega_i^{min}(b_i') q(b_i', \beta_{-i}).
\]

Then increasing $\omega_i^{min}(b_i')$ would increase the left side of the information-gathering constraint \eqref{ginger} without affecting the right side, introducing slack into the constraint that the principal could use to reduce the cost of inducing information gathering.  Hence, it must be the case that 
\begin{eqnarray}\label{khan}
	\omega_i^{min}(b_i) q(b_i, \beta_{-i}) = \omega_i^{min}(b_i') q(b_i', \beta_{-i})
\end{eqnarray}
for every $b_i, b_i'\in B_i$.   Therefore,
\begin{align*}
	\Pi_i^A(\omega_i(\beta_i^{min}, \beta_{-i}), \beta_i^{min}, \beta_{-i})
	& = \max_{b_i\in B_i} \omega_i^{min}(b_i) q(b_i, \beta_{-i}) + c_i \\
	& = \omega_i^{min}(b_i) q(b_i, \beta_{-i}) + c_i
\end{align*}
for every $b_i\in B_i$, where the first equality is a rewriting of the information-gathering constraint and the second applies \eqref{khan}.  

The proof now proceeds by 	contradiction. Suppose that ${\rm B}^{min}_i(\beta_{-i})$ is not single valued. In particular, 	suppose that 	$\tilde{\beta}_i^{min}, \bar{\beta}_i^{min}\in {\rm B}^{min}_i(\beta_{-i})$, with 	$\tilde{\beta}_i^{min}\neq \bar{\beta}_i^{min}$. Let 	$\tilde{\omega}_i^{min} = \www_i(	\tilde{\beta}_i^{min}, \beta_{-i})$ and 	$\bar{\omega}_i^{min} = \www_i(	\bar{\beta}_i^{min}, \beta_{-i})$. This implies there exist two 	consecutive bids $b_i,b'_i\in B_i$, with $b_i\neq b'_i$, such that
\[
\frac{\tilde{\omega}_i^{min}(b_i')}{\tilde{\omega}_i^{min}(b_i)} \neq
\frac{\bar{\omega}_i^{min}(b_i')}{\bar{\omega}_i^{min}(b_i)}\,.
\]
Therefore, it must be the case that either $\tilde{\omega}_i^{min}(b_i') 	\neq \bar{\omega}_i^{min}(b_i')$ or $\tilde{\omega}_i^{min}(b_i)\neq 	\bar{\omega}_i^{min}(b_i)$, or both. Suppose $\tilde{\omega}_i^{min}(b_i') 	\neq \bar{\omega}_i^{min}(b_i')$ (the argument is the same for 	$b_i$). We may take $\tilde{\omega}_i^{min}(b_i') > 	\bar{\omega}_i^{min}(b_i')$. Then

\begin{align*}
	\Pi_i^A(\omega_i(\tilde \beta_i^{min}, \beta_{-i}), \tilde \beta_i^{min}, \beta_{-i})
	& = \tilde{\omega}_i^{min}(b_i') q(b_i', \beta_{-i}) + c_i \\
	& > \bar{\omega}_i^{min}(b_i') q(b_i', \beta_{-i} ) + c_i \\
	& = 	\Pi_i^A(\omega_i(\bar \beta_i^{min}, \beta_{-i}), \bar \beta_i^{min}, \beta_{-i})\,,
\end{align*}
which contradicts the fact that $\tilde{\beta}_i^{min}\in
{\rm B}^{min}_i(\beta_{-i})$.
\hfill\rule{.1in}{.1in}

\bibliographystyle{plain}
\bibliography{Overbidding}

\end{document}